\documentclass[aps,prx,reprint,superscriptaddress,amsmath,amssymb,floatfix]{revtex4-2}
\usepackage{graphicx}
\usepackage{bm}
\usepackage[hidelinks]{hyperref}

\begin{document}

\title{Continuum theory of electron--phonon coupling and superconducting pairing \\in twisted WSe$_2$ and MoTe$_2$}
\author{Cheng Xu}
\affiliation{Max Planck Institute for Chemical Physics of Solids, 01187, Dresden, Germany}
\author{Ning Mao}
\affiliation{Max Planck Institute for Chemical Physics of Solids, 01187, Dresden, Germany}
\author{Yang Zhang}
\affiliation{Department of Physics and Astronomy, University of Tennessee, Knoxville, TN 37996, USA}
\affiliation{Min H.\ Kao Department of Electrical Engineering and Computer Science, University of Tennessee, Knoxville, Tennessee 37996, USA}
\begin{abstract}
The recent discovery of superconductivity in twisted transition-metal dichalcogenide bilayers raises the question of its pairing mechanism. Theoretical models have largely focused on electron--electron interactions, incorporating phonons only through phenomenological couplings. Here, we develop a parameter-free multiscale framework that combines large-scale first-principles calculations with continuum models to resolve the electron--phonon coupling in twisted MoTe$_2$ and WSe$_2$ across the entire moir\'e Brillouin zone. We find that the coupling is strongly enhanced near the van Hove singularity of the topmost valence band, with the coupling constant $\lambda$ reaching $0.27$ in twisted WSe$_2$ at $3^\circ$ and increasing further under a displacement field. Solving the Eliashberg equations with the momentum-resolved electron--phonon interaction and screened Coulomb repulsion, we reproduce key features of the superconductivity observed in twisted WSe$_2$, including its confinement to a narrow filling range near the van Hove singularity and its dependence on the displacement field. Remarkably, we also identify an unconventional $f$-wave-like state in which electron--phonon coupling provides the pairing attraction and screened Coulomb repulsion selects the sign-changing channel.
\end{abstract}

\maketitle
\section{Introduction}

Moir\'e superlattices of transition-metal dichalcogenides (TMDs) host a wide
variety of strongly correlated and topological electronic
phases~\cite{Andrei2020,Kennes2021,Mak2022,Wilson2021,Ju2024}. In twisted TMD
bilayers, the long-wavelength moir\'e potential folds the spin--valley-locked
valence bands with large effective masses into narrow minibands where Coulomb
interactions dominate over kinetic energy, while the layer degree of freedom
gives them nontrivial topology~\cite{Wu2019,XuC2024,XuC2025b}. The
electronic structure of twisted TMD bilayers is also
highly tunable: the twist angle governs the overall bandwidth~\cite{Devakul2021},
whereas electrostatic gating independently controls the carrier filling and
perpendicular displacement field within a single device~\cite{Ghiotto2021},
allowing continuous tuning of the layer polarization~\cite{Anderson2023}, van
Hove singularities~\cite{Hsu2021,Knuppel2025}, and band topology~\cite{Foutty2024,ZhangX2024}.
Such tunability has led to the observation of numerous
interaction-driven phases, ranging from correlated insulators and
generalized Wigner
crystals~\cite{Regan2020,Tang2020,WangL2020,JiaoP2026,XuY2020,LiH2021,Ghiotto2021,LiT2021}
to zero-field integer and fractional Chern insulators in twisted
MoTe$_2$~\cite{Cai2023,Zeng2023,Park2023,XuF2023,ChangX2026,LiuF2025,Redekop2024,Ji2024,Park2025,XuF2025b}.

Recent experiments have also observed unconventional superconductivity in
twisted TMD bilayers. In twisted WSe$_2$, experiments across twist angles of
$3.5^\circ$--$5.0^\circ$~\cite{Xia2025,Guo2025,Xia2026,Guo2026} reveal a
continuous phase evolution within the valley-degenerate regime:
superconductivity emerges in a narrow window of carrier density and
displacement field near one hole per moir\'e unit cell. As the twist angle
increases from $3.5^\circ$ to $5.0^\circ$, the optimal transition temperature
rises from about $200$~mK to $430$~mK, while the superconducting pocket moves
from near zero to finite displacement field, where at $5.0^\circ$ it lies close
to the van Hove singularity. At the smaller twist angles, superconductivity
borders a correlated insulator at half filling of the moir\'e band, and a bandwidth-tuned Mott transition is observed~\cite{Xia2025,Xia2026}. Doping this Mott insulator produces stripe phases
that give way to superconductivity~\cite{ZhangY2026}, and a further
superconducting dome develops out of an extended strange metal far from both
the Mott insulator and the van Hove singularity~\cite{Xia2026b}.

In twisted MoTe$_2$, where stronger correlations stabilize spontaneous valley polarization, superconductivity spans two
distinct regimes across twist angles~\cite{XuF2025,Sun2026}. Within the
valley-polarized topological regime at $\theta \approx 3.8^\circ$--$3.9^\circ$,
superconductivity develops out of an anomalous-Hall normal state around zero
displacement field at fillings of $0.71$--$0.76$ holes per moir\'e unit cell,
in close proximity to fractional and reentrant quantum anomalous Hall states,
with an onset temperature up to $1.2$~K and zero resistance below
$300$~mK~\cite{XuF2025}. Above $\theta \approx 5.6^\circ$, once valley
polarization is suppressed, superconductivity with transition temperatures up to
$225$~mK re-emerges from a valley-degenerate normal state at finite displacement
field near one hole per moir\'e unit cell and the van Hove singularity, closely
mirroring twisted WSe$_2$~\cite{Sun2026}. At an intermediate angle of
$4.8^\circ$, tuning to the van Hove singularity instead produces signatures of
topological magnetism~\cite{ParkH2026}. Superconductivity has also been reported
in alternating twisted trilayer WSe$_2$~\cite{Jeong2026}.

Most theoretical studies of these superconducting phases have focused
on purely electronic mechanisms, treating the underlying lattice as
rigid. Proposed mechanisms include chiral Kohn--Luttinger or anyon pairing near
the fractional quantum anomalous Hall state in small-angle twisted
MoTe$_2$~\cite{XuC2025,Guerci2025,Shi2025,Nosov2026,ChenY2026,ZouN2026}, and
antiferromagnetic fluctuations, screened Coulomb repulsion, and doped-Mott
physics in the valley-degenerate regime of twisted WSe$_2$ and larger-angle
twisted MoTe$_2$~\cite{Schrade2024,Fischer2025,Qin2025,Christos2025,Chubukov2025,Xie2025,Kim2025,Tuo2025,Hsu2021,Klebl2023,WuY2023}.
However, the moir\'e lattice relaxes to enlarge the
energetically favored stacking regions~\cite{Enaldiev2020}, and the relaxed
superlattice hosts collective moir\'e phonons with energies of a few
meV~\cite{Koshino2019,Ochoa2019,Lu2022,Maity2020,Maity2023,RamosAlonso2025}.
Raman spectroscopy of twisted bilayer MoS$_2$ confirms that lattice
reconstruction strongly renormalizes the phonon spectrum~\cite{Quan2021}.
In twisted bilayer graphene, electron--phonon coupling and
phonon-mediated pairing have been studied
extensively~\cite{Choi2018,WuF2018,Lian2019,WuF2019,Angeli2019,Koshino2020,Cea2021,ZhuZ2026}.
There, acoustic phonons mediate attraction in unconventional channels as well,
and spin-triplet $f$-wave pairing is degenerate with $s$-wave pairing because
each valley has its own spin rotation symmetry~\cite{WuF2019}. The same
mechanism has been proposed for spin-triplet superconductivity in rhombohedral
trilayer and Bernal bilayer graphene~\cite{Chou2021,Chou2022}.
Existing studies of phonon effects on superconductivity in twisted TMDs
have not resolved these collective modes, relying instead on phenomenological
constant attractions or symmetry-allowed contact couplings to monolayer phonons
within the electronic continuum model~\cite{Zhu2025,Christos2025}. A
microscopic theory that links the relaxed moir\'e phonons to the electronic flat
bands and superconducting pairing in twisted TMDs is therefore still
needed.

\begin{figure*}[t]
  \centering
  \includegraphics[width=\textwidth]{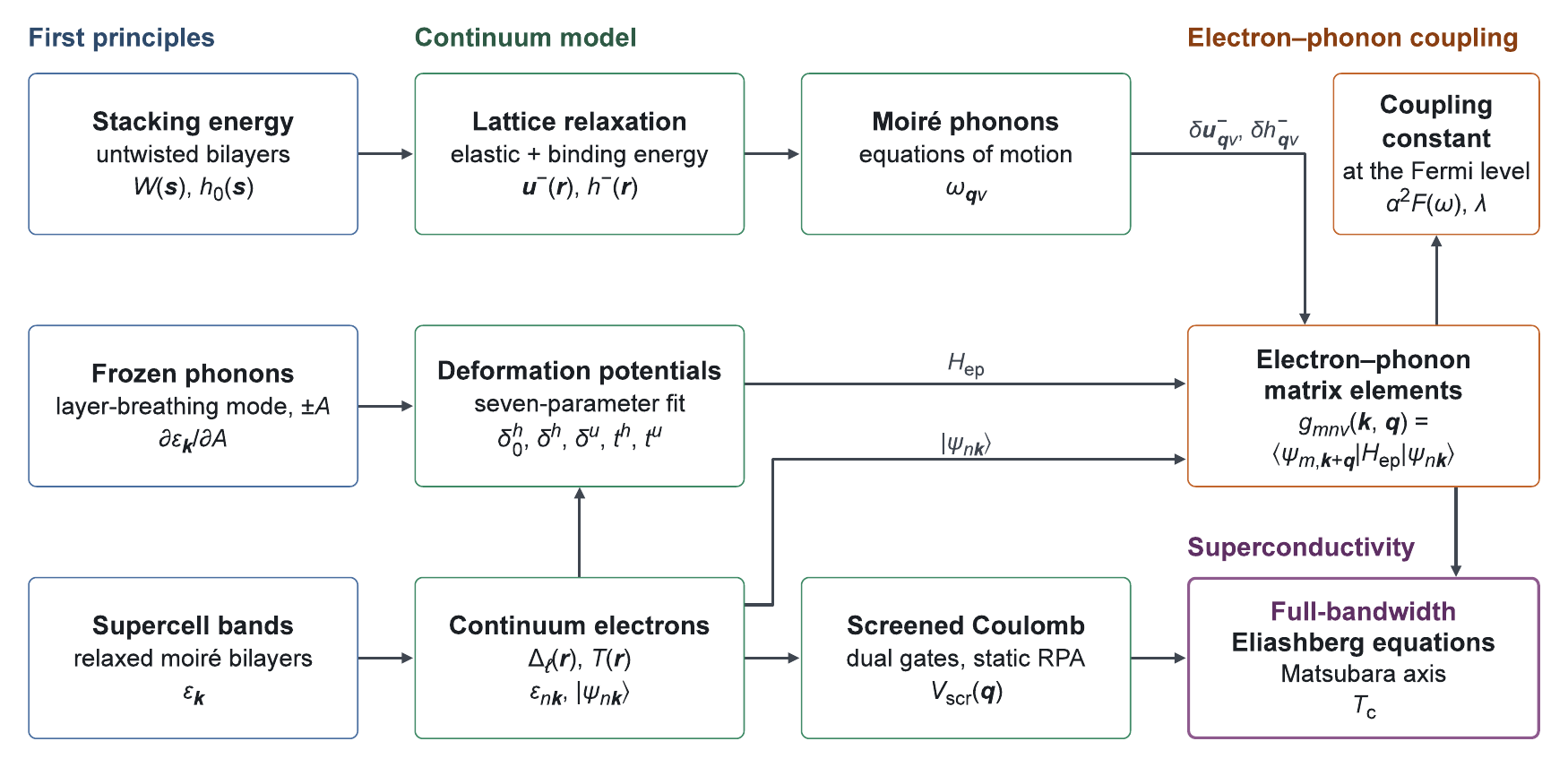}
  \caption{Multiscale workflow connecting first-principles calculations to
  electron--phonon coupling and superconductivity in twisted bilayer TMDs.
First-principles inputs from untwisted bilayers and relaxed moir\'e supercells
(left) parameterize the continuum models of lattice relaxation, moir\'e
phonons, electronic bands, and deformation potentials (middle). The
resulting continuum eigenstates and electron--phonon coupling $H_{\mathrm{ep}}$
yield the momentum-resolved matrix elements $g_{mn\nu}(\bm k,\bm q)$ and coupling
strength $\lambda$ (top right), which combine with the statically
screened Coulomb interaction $V_{\mathrm{scr}}(\bm q)$ in the
full-bandwidth Eliashberg equations to determine $T_c$ (bottom right).}
  \label{fig:workflow}
\end{figure*}

In this work, we develop a microscopic theory of electron--phonon coupling and
superconductivity in twisted TMDs by combining large-scale first-principles
calculations with continuum models (Fig.~\ref{fig:workflow}). We
describe the twisted bilayer as two coupled elastic membranes that stretch and
bend, including the leading geometric coupling between
in-plane strain and out-of-plane corrugation, together with a first-principles
interlayer binding energy that depends on the local stacking and interlayer
spacing. Minimizing this continuum energy yields the relaxed moir\'e structure
with both in-plane reconstruction and out-of-plane corrugation, and expanding
around the equilibrium configuration determines the dispersion and eigenmodes
of the collective moir\'e phonons across the moir\'e Brillouin zone. To couple
these modes to the continuum valence bands of twisted MoTe$_2$ and WSe$_2$, we
expand the intralayer moir\'e potential and interlayer tunneling to linear order
in the relative in-plane sliding and out-of-plane breathing displacements. The
resulting deformation potentials are fitted to first-principles frozen-phonon
calculations of relaxed moir\'e supercells at the $\Gamma$ point, which then
enables us to evaluate the momentum- and branch-resolved electron--phonon matrix
elements across the entire moir\'e Brillouin zone.

Because the electron--phonon coupling $\lambda$ becomes sizable near the van Hove
singularity while the narrow bandwidth exceeds the meV-scale phonon energies by
only about an order of magnitude, neither weak-coupling BCS theory nor the
conventional Fermi-surface approximation is adequate. We therefore solve the
momentum-resolved, full-bandwidth Eliashberg equations on the Matsubara axis,
incorporating both the retarded phonon-mediated attraction and the Coulomb
interaction screened within the random-phase approximation (RPA).

Because the normal state enters as a valley-degenerate metal with
statically screened interactions, our theory addresses superconductivity that
emerges from a Fermi liquid near the van Hove singularity, as in twisted WSe$_2$
near $5^\circ$~\cite{Guo2025} and in twisted MoTe$_2$ above
$5.6^\circ$~\cite{Sun2026}. Superconductivity next to the Mott insulator, the
stripe phases, and the strange metal~\cite{Xia2026,ZhangY2026,Xia2026b} involves local moments and strong correlations beyond this description, and so does
superconductivity in the valley-polarized regime of twisted
MoTe$_2$~\cite{XuF2025}.

We find that the electron--phonon coupling $\lambda$ is
dominated by low-energy moir\'e phonons of a few meV and forms a sharp
ridge along the van Hove singularity of the top valence band, reaching
$\lambda \approx 0.80$ in twisted MoTe$_2$ and $0.27$ in twisted WSe$_2$ at
$\theta = 3^\circ$. Applying a perpendicular displacement field shifts this
ridge to higher hole fillings along the field-tuned van Hove trajectory and
further enhances the coupling. This
phonon-mediated attraction alone would stabilize conventional $s$-wave-like
pairing over a wide range of fillings of the top valence band at small twist angles, with $T_c$
reaching $0.5$~K in twisted MoTe$_2$. However, once the screened Coulomb
repulsion is included, this broad superconducting region is suppressed except
within a narrow strip along the van Hove trajectory selected by a finite
displacement field, consistent with experimental observations in the
valley-degenerate regime of twisted WSe$_2$ near $5^\circ$. At zero displacement
field, the repulsion eliminates the conventional $s$-wave-like state and leaves
a phonon-mediated unconventional $f$-wave-like state whose gap changes sign
between the two inequivalent corners of the moir\'e Brillouin zone.
Unlike the symmetry-enforced $s$/$f$ degeneracy of phonon pairing in graphene~\cite{WuF2019,Chou2021}, this state becomes competitive because the $\kappa$ and $\kappa'$ hole pockets are polarized onto opposite layers. These results show that moir\'e phonons
shape the superconductivity of twisted TMDs and can
cooperate with Coulomb repulsion to mediate unconventional pairing.

The remainder of this paper is organized as follows. In Sec.~\ref{sec:phonon},
we introduce the continuum models for the moir\'e phonons and electrons. In
Sec.~\ref{sec:epc}, we construct the deformation-potential ansatz, fit its
parameters to first-principles frozen-phonon calculations, and analyze the
dependence of the electron--phonon coupling strength on twist angle and
displacement field. In Sec.~\ref{sec:sc}, we formulate the full-bandwidth
Eliashberg equations with the RPA-screened Coulomb interaction, examine the
superconducting state below $T_c$ at a representative point, and discuss the
phase diagram at zero displacement field, the origin of the $f$-wave-like
pairing, and the phase diagram at finite displacement field. Finally, we
summarize our conclusions in Sec.~\ref{sec:conclusion}.

\section{Continuum models of phonons and electrons}\label{sec:phonon}

\begin{figure}[t]
  \centering
  \includegraphics[width=\columnwidth]{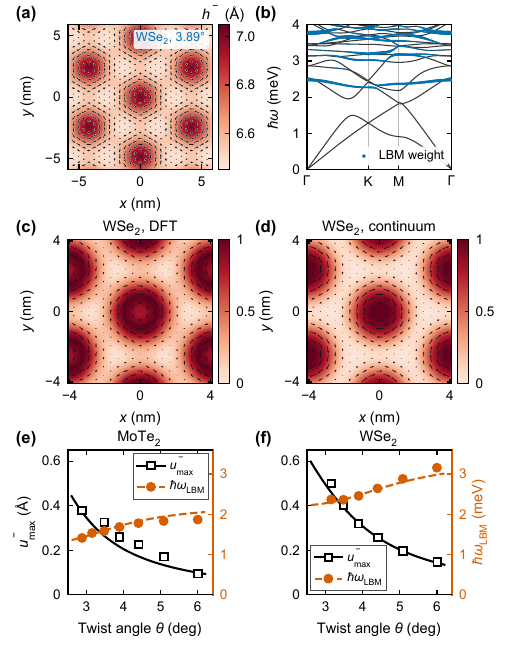}
\caption{Lattice relaxation and low-energy moir\'e phonons in twisted bilayer
MoTe$_2$ and WSe$_2$.
(a) Relaxed structure of twisted WSe$_2$ at $\theta=3.89^\circ$, where the
color map shows the interlayer spacing $h^-(\bm r)$ and the arrows indicate the
relative in-plane displacement field $\bm u^-(\bm r)$.
(b) Moir\'e phonon dispersion of twisted WSe$_2$ at $\theta=3.89^\circ$ along
$\Gamma$--K--M--$\Gamma$. The size of the blue markers is proportional to the
layer-breathing mode weight, defined by the projection of each mode onto
uniform relative out-of-plane motion.
(c), (d) Real-space pattern of the $\Gamma$-point layer-breathing mode in
twisted WSe$_2$ at $\theta=3.89^\circ$ from (c) first-principles calculations
and (d) the continuum model, where the color map shows the relative
out-of-plane displacement $\delta h^-$ and the arrows indicate the relative in-plane displacement $\delta\bm u^-$, each normalized to its maximum in each panel.
(e), (f) Twist-angle dependence of the maximum relative in-plane
displacement $u^-_{\max}=\max_{\bm r}|\bm u^-(\bm r)|$ on the left axis and the energy $\hbar\omega_{\mathrm{LBM}}$ of the $\Gamma$-point
layer-breathing mode (LBM) on the right axis for MoTe$_2$ and
WSe$_2$. The curves show the continuum-model results, and the symbols show the atomistic benchmarks:
$u^-_{\max}$ from MLFF-relaxed supercells and $\hbar\omega_{\mathrm{LBM}}$ from
first-principles phonon calculations.}
  \label{fig:relaxation-phonons}
\end{figure}

\subsection{Continuum elastic functional and lattice relaxation}\label{sec:lagrangian}

We begin by determining the equilibrium relaxed structure of the moir\'e
bilayer within continuum elasticity theory, which applies at small twist angles
where the moir\'e period greatly exceeds the monolayer lattice
constant~\cite{Nam2017,Koshino2019,Enaldiev2020}. Specifically, we model the
bilayer as two coupled elastic membranes, each described by an in-plane
displacement field $\bm u_l(\bm r)$ and an out-of-plane height profile
$h_l(\bm r)$ measured from a common reference plane~\cite{Xie2023,Dai2016}. The total
potential energy functional is the sum of the intralayer elastic energies and
the interlayer binding energy,
\begin{equation}
  U = U_1 + U_2 + U_{\mathrm{binding}} .
  \label{eq:total-energy}
\end{equation}

The intralayer elastic energy $U_l$ comprises in-plane stretching and
out-of-plane bending contributions,
\begin{equation}
  U_l = \int d^2r \left[ \tfrac12\,\bm\varepsilon_l : \mathbb C : \bm\varepsilon_l
        + \tfrac{\kappa_{\mathrm b}}{2}\left(\nabla^2 h_l\right)^2 \right],
  \label{eq:layer-energy}
\end{equation}
where the double contraction denotes
$\bm\varepsilon_l : \mathbb C : \bm\varepsilon_l = \sum_{ijkl}\varepsilon_{l,ij}\,\mathbb C_{ijkl}\,\varepsilon_{l,kl}$,
$\mathbb C$ is the isotropic monolayer stiffness tensor,
$\mathbb C_{ijkl} = \lambda_{\mathrm L}\,\delta_{ij}\delta_{kl}
+ \mu_{\mathrm L}\left(\delta_{ik}\delta_{jl} + \delta_{il}\delta_{jk}\right)$, with the
Lam\'e coefficients $\lambda_{\mathrm L}$ and $\mu_{\mathrm L}$, and $\kappa_{\mathrm b}$ is the bending
rigidity. As in the F\"oppl--von K\'arm\'an theory of thin
plates~\cite{LandauElasticity}, the strain tensor $\bm\varepsilon_l$ retains
the leading geometric nonlinearity, which couples in-plane deformation to
out-of-plane corrugation,
\begin{equation}
  \varepsilon_{l,ij} = \tfrac12\left(\partial_i u_{l,j} + \partial_j u_{l,i}\right)
                     + \tfrac12\,\partial_i h_l\,\partial_j h_l .
  \label{eq:strain}
\end{equation}

Because the interlayer interaction depends only on the relative displacement
between the two layers, it is convenient to introduce the center-of-mass and
relative coordinates
\begin{equation}
  \bm u^{\pm} = \bm u_1 \pm \bm u_2 , \qquad h^{\pm} = h_1 \pm h_2 ,
  \label{eq:sum-difference}
\end{equation}
where $h^-$ is the local interlayer spacing. In the long-wavelength moir\'e
regime, the bilayer locally resembles an untwisted bilayer whose atomic
stacking is set by the rigid twist together with the relative in-plane
displacement $\bm u^-$. The interlayer binding energy is therefore a local
functional of the relative coordinates,
\begin{equation}
  U_{\mathrm{binding}} = \int d^2r\; W(\bm u^-, h^-),
  \label{eq:interlayer-energy}
\end{equation}
where $W(\bm u^-, h^-)$ is the first-principles binding energy per unit area of
an untwisted bilayer at the corresponding local stacking and interlayer
spacing.

For a homobilayer of identical monolayers, the elastic energy separates cleanly
into the symmetric and antisymmetric strain channels
$\bm E_\pm = \bm\varepsilon_1 \pm \bm\varepsilon_2$, yielding the total energy
functional
\begin{multline}
  U = \int d^2r \Big[ \tfrac14\,\bm E_+ : \mathbb C : \bm E_+
      + \tfrac14\,\bm E_- : \mathbb C : \bm E_- \\
      + \tfrac{\kappa_{\mathrm b}}{4}\left( (\nabla^2 h^+)^2 + (\nabla^2 h^-)^2 \right)
      + W(\bm u^-, h^-) \Big],
  \label{eq:energy}
\end{multline}
where $\bm E_\pm = \bm e(\bm u^\pm) + \tfrac14\left( \nabla h^+ \otimes \nabla h^\pm
+ \nabla h^- \otimes \nabla h^\mp \right)$, with the linear strain tensor
$e_{ij}(\bm u) = \tfrac12(\partial_i u_j + \partial_j u_i)$ and the outer
product $(\bm a \otimes \bm b)_{ij} = a_i b_j$.

By layer symmetry, the two monolayers corrugate symmetrically about the
midplane in static equilibrium, so that $h^+ = 0$. Minimizing $U$ with respect
to $\bm u^+$, $\bm u^-$, and $h^-$ then yields the coupled equilibrium
equations
\begin{align}
  \nabla\cdot\bm\Sigma^+ &= 0 , \label{eq:eq-up} \\
  \nabla\cdot\bm\Sigma^- &= 2\,\partial_{\bm u^-} W , \label{eq:eq-um} \\
  \kappa_{\mathrm b}\nabla^4 h^- &= \tfrac12 \nabla\cdot\left( \bm\Sigma^+ \nabla h^- \right)
     - 2\,\partial_{h^-} W , \label{eq:eq-hm}
\end{align}
where $\bm\Sigma^\pm = \mathbb C : \bm E_\pm$ are the corresponding stress
tensors. These equilibrium equations capture the competition
between interlayer binding and intralayer elasticity: $\bm u^-$ relaxes to
expand the low-energy stacking domains, $h^-$ adjusts the interlayer spacing
to the local stacking, and the resulting out-of-plane corrugation drives a
center-of-mass displacement $\bm u^+$ via the stress $\bm\Sigma^+$. Exploiting the
moir\'e periodicity of all displacement fields, we solve these coupled
equations self-consistently in a plane-wave basis of moir\'e
reciprocal-lattice vectors.

\subsection{Generalized stacking fault energy from first principles}\label{sec:gsfe}

Solving the equilibrium equations requires the explicit dependence of the
interlayer binding energy $W(\bm u^-, h^-)$ on the local stacking and interlayer
spacing. We obtain it from the generalized stacking fault energy (GSFE) of
untwisted bilayers, computed with density-functional theory (DFT). Starting from
AA stacking, we shift the top layer rigidly by a stacking vector $\bm s$ on a
$12\times12$ grid spanning the monolayer unit cell. At each $\bm s$, we relax the
out-of-plane atomic coordinates at fixed in-plane registry, which gives the
minimum binding energy and the equilibrium interlayer spacing $h_0(\bm s)$.

The resulting GSFE landscape has the same structure in both materials. The AA
stacking, where identical atoms of the two layers are vertically aligned, is the
energy maximum and has the largest interlayer spacing. The MX and XM stackings,
where the metal atoms of one layer are vertically aligned with the
chalcogen atoms of the other,
are degenerate energy minima with the smallest spacing. This strong stacking
dependence of both the binding energy and the interlayer spacing drives the
moir\'e lattice relaxation. The computational details and the full GSFE
landscapes of both materials are given in the Supplemental Material.

The continuum functional needs both the equilibrium spacing, which sets the
out-of-plane corrugation, and the curvature of $W$ in the spacing, which sets the
interlayer breathing stiffness. We obtain both from a separable
approximation~\cite{Xie2023}. The stacking enters only through the local binding
depth $\epsilon(\bm r)$ and the local equilibrium spacing $h_0(\bm r)$. At fixed
stacking, $W$ depends on $h^-$ through the universal shape of a $12$--$6$
Lennard-Jones potential, which we expand to second order around $h_0(\bm r)$,
\begin{equation}
  W(\bm u^-, h^-) \simeq \epsilon(\bm r) \left[ -1 + 36 \left( \frac{h^-}{h_0(\bm r)} - 1 \right)^2 \right].
  \label{eq:binding-form}
\end{equation}
In this approximation, the GSFE data fix $\epsilon$ and $h_0$ at each stacking
vector $\bm s$, and the Lennard-Jones shape sets the curvature of $W$ in $h^-$,
that is, the local breathing stiffness, without a separate fit. Because
$\epsilon(\bm s)$ and $h_0(\bm s)$ are periodic on the monolayer lattice and
even in $\bm s$ by layer-exchange symmetry, substituting the local stacking
vector of the twisted bilayer maps each monolayer reciprocal-lattice vector
$\bm g$ onto a moir\'e reciprocal-lattice vector $\bm G_{\bm g}$,
\begin{equation}
  \epsilon(\bm r) = \sum_{\bm g} \epsilon_{\bm g}\,
     e^{i\left(\bm g\cdot\bm u^-(\bm r) + \bm G_{\bm g}\cdot\bm r\right)},
  \label{eq:binding-fourier}
\end{equation}
and analogously for $h_0(\bm r)$, where $\epsilon_{\bm g}$ are the Fourier
coefficients of the DFT data on the monolayer reciprocal lattice.

The remaining parameters characterize the individual monolayers. The Lam\'e
coefficients $\lambda_{\mathrm L}$ and $\mu_{\mathrm L}$ come from first-principles relaxed-ion elastic
constants~\cite{Duerloo2012}, the bending rigidity $\kappa_{\mathrm b}$ from first-principles
monolayer bending calculations~\cite{Kumar2020}, and the areal mass density
$\rho$ from the lattice constant $a$ and the atomic masses
(Table~\ref{tab:materials}). With these parameters, solving the equilibrium
equations gives the relaxed structure shown in Fig.~\ref{fig:relaxation-phonons}(a)
for WSe$_2$ at $\theta = 3.89^\circ$. The interlayer spacing $h^-(\bm r)$ varies
smoothly from its minimum in the MX and XM domains to its maximum at the AA
regions. The relative in-plane displacement $\bm u^-(\bm r)$ forms vortices
around the AA centers, which expand the energetically favored MX and XM domains.
Atomistic machine-learning force-field (MLFF) simulations~\cite{Mao2024,Mao2026}
provide an independent check: for both MoTe$_2$ and WSe$_2$, the continuum model
reproduces the twist-angle dependence of the maximum relative in-plane
displacement $u^-_{\max}$ found in these simulations
[Figs.~\ref{fig:relaxation-phonons}(e) and \ref{fig:relaxation-phonons}(f)].

\begin{table}[t]
  \caption{Parameters of the phonon continuum model for twisted bilayer
  MoTe$_2$ and WSe$_2$. The monolayer Lam\'e coefficients $\lambda_{\mathrm L}$ and $\mu_{\mathrm L}$
  are taken from Ref.~\cite{Duerloo2012}, and the bending rigidity $\kappa_{\mathrm b}$ is
  the direction-averaged value from Ref.~\cite{Kumar2020}. The interlayer
  binding-energy difference $\Delta W = W_{\mathrm{AA}} - W_{\mathrm{MX}}$ (per
  monolayer unit cell) and the equilibrium interlayer spacings $h_0$ at AA and
  MX stackings are obtained from our first-principles GSFE calculations.}
  \label{tab:materials}
  \begin{ruledtabular}
  \begin{tabular}{lcc}
    & MoTe$_2$ & WSe$_2$ \\
    \hline
    Lattice constant $a$ (\AA) & $3.522$ & $3.28$ \\
    Areal mass density $\rho$ ($10^{-6}$~kg/m$^2$) & $5.43$ & $6.09$ \\
    Lam\'e coefficient $\lambda_{\mathrm L}$ (N/m)~\cite{Duerloo2012} & $21.0$ & $22.0$ \\
    Lam\'e coefficient $\mu_{\mathrm L}$ (N/m)~\cite{Duerloo2012} & $29.5$ & $48.5$ \\
    Bending rigidity $\kappa_{\mathrm b}$ (eV)~\cite{Kumar2020} & $11.2$ & $11.25$ \\
    $\Delta W$ (meV) & $53$ & $116$ \\
    $h_0$ at AA / MX (\AA) & $7.93$ / $7.12$ & $7.07$ / $6.47$ \\
    Van der Waals correction & dDsC & DFT-D2 \\
  \end{tabular}
  \end{ruledtabular}
\end{table}

\subsection{Equations of motion and moir\'e phonon spectrum}\label{sec:phonon-eom}

Both the interlayer binding energy $W(\bm u^-, h^-)$ and the moir\'e
electronic Hamiltonian (Sec.~\ref{sec:epc}) depend only on the relative
interlayer coordinates $(\bm u^-, h^-)$. Center-of-mass displacements
$(\bm u^+, h^+)$ leave the local stacking registry unchanged and couple only
weakly to the relative modes through gradients of the equilibrium corrugation.
We therefore hold the center-of-mass coordinates fixed at their static
equilibrium values ($\bm u^+ = \bm u^+_{\mathrm{eq}}$, $h^+ = 0$) and retain
only the relative coordinates $(\bm u^-, h^-)$ in the lattice dynamics. Since
both monolayers have the same areal mass density $\rho$, the kinetic energy
of the relative motion is
\begin{equation}
  T = \frac{\rho}{4} \int d^2r
        \left( |\dot{\bm u}^-|^2 + (\dot h^-)^2 \right).
  \label{eq:kinetic}
\end{equation}
The Euler--Lagrange equations of the Lagrangian $L = T - U$ then give the
coupled equations of motion
\begin{align}
  \rho\,\ddot{\bm u}^- &= \nabla\cdot\bm\Sigma^- - 2\,\partial_{\bm u^-} W ,
     \label{eq:eom-um} \\
  \rho\,\ddot h^- &= -\kappa_{\mathrm b}\nabla^4 h^-
     + \tfrac12 \nabla\cdot\left( \bm\Sigma^+ \nabla h^- \right)
     - 2\,\partial_{h^-} W , \label{eq:eom-hm}
\end{align}
where $\bm\Sigma^+ = \mathbb C : \bigl[\bm e(\bm u^+_{\mathrm{eq}}) + \tfrac14 \nabla h^- \otimes \nabla h^-\bigr]$ retains the static center-of-mass strain together with the nonlinear corrugation contribution.
In the static limit, these equations reduce to the equilibrium conditions that
determine the relaxed structure.

Moir\'e phonons are small oscillations about this structure. Linearizing the
equations of motion for harmonic fluctuations $\delta\bm q(\bm r)e^{-i\omega t}$
gives the phonon eigenvalue problem
\begin{equation}
  \rho\,\omega^2\, \delta\bm q = \mathcal K\, \delta\bm q ,
  \qquad
  \delta\bm q = \left( \delta\bm u^-, \delta h^- \right),
  \label{eq:phonon-eigen}
\end{equation}
where the dynamical stiffness operator $\mathcal K$ is twice the second
variation of $U$ with respect to $(\bm u^-, h^-)$ at the relaxed
structure. Besides the membrane elasticity and bending rigidity of each layer,
$\mathcal K$ contains the local Hessian of $W$, which reconstructs the
relative modes and couples $\delta\bm u^-$ to $\delta h^-$. The relaxed
background also stiffens the out-of-plane vibrations $\delta h^-$ through both
the static membrane stress $\bm\Sigma^+_{\mathrm{eq}}$ and the variation of the
corrugation strain $\tfrac14\nabla h^-\otimes\nabla h^-$.

All these terms inherit the moir\'e periodicity of the relaxed structure, so
the phonon eigenmodes take the Bloch form
$\delta\bm q(\bm r) = e^{i\bm q\cdot\bm r} \sum_{\bm G} \delta\bm q_{\bm G}\,
e^{i\bm G\cdot\bm r}$, where $\bm q$ lies in the moir\'e Brillouin zone (MBZ)
and $\bm G$ runs over the moir\'e reciprocal-lattice vectors. In this basis,
$\mathcal K$ becomes a dynamical matrix whose couplings between $\bm G$ and
$\bm G'$ are set by the Fourier harmonics of the relaxed fields. Diagonalizing it
gives the moir\'e phonon frequencies $\omega_{\nu\bm q}$ and mode profiles
$\bm\phi_{\nu\bm q}(\bm r)$. We normalize each mode profile so that
$A_m^{-1}\!\int_{A_m} d^2r\,|\bm\phi_{\nu\bm q}(\bm r)|^2 = \sum_{\bm G}|\bm\phi_{\nu\bm q,\bm G}|^2 = 1$,
where $A_m$ is the moir\'e unit-cell area. Each normal mode then behaves as a
harmonic oscillator of effective mass $\rho A_m/2$. The resulting spectrum of
twisted WSe$_2$ at $\theta = 3.89^\circ$ is shown in
Fig.~\ref{fig:relaxation-phonons}(b). Its lowest branches at $\Gamma$ are
the two moir\'e sliding modes, above which the moir\'e potential folds the
relative in-plane and out-of-plane vibrations into a dense manifold of
dispersive and nearly flat minibands below $4$~meV.

\subsection{Layer-breathing mode}\label{sec:lbm}

Recent first-principles calculations on twisted TMD bilayers have shown that, among the low-energy moir\'e phonons, the layer-breathing mode (LBM), in which
the two layers oscillate out of phase perpendicular to the plane, exhibits
particularly strong electron--phonon coupling~\cite{Mao2026}. To identify this
mode in our continuum spectrum, we project each eigenmode onto the uniform
($\bm G = 0$) component of $\delta h^-$, indicated by the size of the blue
markers in Fig.~\ref{fig:relaxation-phonons}(b). Unlike in an untwisted
bilayer, where the zone-center LBM is a spatially uniform out-of-plane
vibration, the LBM here is reconstructed on the moir\'e scale by the dependence
of $W(\bm u^-, h^-)$ on both the local stacking and the interlayer spacing. The
binding curvature $\partial_{h^-}^2 W$ is smaller in the AA regions than in the
MX/XM domains, so the breathing amplitude $\delta h^-(\bm r)$ concentrates
around the AA centers. The mixed derivative $\partial_{\bm u^-}\partial_{h^-} W$
further couples this breathing to a relative in-plane displacement
$\delta\bm u^-(\bm r)$ that circulates around each AA region.

For twisted WSe$_2$ at $\theta = 3.89^\circ$,
Figs.~\ref{fig:relaxation-phonons}(c) and \ref{fig:relaxation-phonons}(d)
compare the $\Gamma$-point LBM obtained from first-principles calculations and
from the continuum model, showing that the continuum model reproduces both the
AA-centered breathing amplitude $\delta h^-$ and the surrounding vortex-like
in-plane displacement $\delta\bm u^-$, with a normalized eigenmode overlap of
$0.97$. At this angle, the continuum mode energy ($2.48$~meV) also matches the
first-principles value ($2.46$~meV). Extending this comparison beyond a single
twist angle, we track the $\Gamma$-point LBM as the lattice relaxation evolves
with $\theta$ in both MoTe$_2$ and WSe$_2$. As shown in
Figs.~\ref{fig:relaxation-phonons}(e) and \ref{fig:relaxation-phonons}(f),
$\hbar\omega_{\mathrm{LBM}}$ rises steadily with increasing twist angle as the
in-plane relaxation weakens, and the continuum model closely follows the
atomistic values across the entire twist-angle range.

\subsection{Continuum model of moir\'e electrons}\label{sec:electron}

\begin{figure}[t]
  \centering
  \includegraphics[width=\columnwidth]{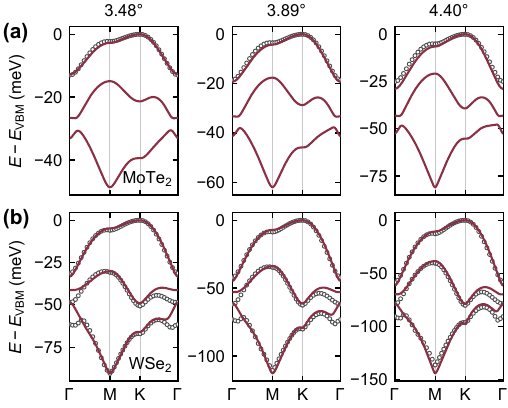}
  \caption{Comparison between the K-valley continuum moir\'e valence bands and
  first-principles calculations for twisted (a) MoTe$_2$ and (b) WSe$_2$ along
  $\Gamma$--M--K--$\Gamma$ at $\theta = 3.48^\circ$, $3.89^\circ$, and
  $4.40^\circ$. The solid curves show the top three valence bands from the
  continuum model, and the open circles denote the DFT results, with all
  energies referenced to the valence-band maximum $E_{\mathrm{VBM}}$.}
  \label{fig:continuum-electrons}
\end{figure}

To describe the low-energy valence holes of the twisted homobilayer at
small twist angles, we adopt the continuum model of
Refs.~\cite{Wu2019,Devakul2021,Mao2024}. In
this model, the valence-band states of the two layers near their K points
$\bm\kappa_\pm$ are coupled by an intralayer moir\'e potential
$\Delta_\ell(\bm r)$ ($\ell = 1, 2$) and an interlayer tunneling $T(\bm r)$.
Since the K and K$'$ valleys are related by time-reversal symmetry, we consider
the K valley, whose Hamiltonian reads
\begin{equation}
  H = \begin{pmatrix}
    -\frac{\hbar^2\hat{\bm k}^2}{2m^*} + \Delta_1(\bm r) + \Delta_D & T(\bm r) \\
    T^*(\bm r) & -\frac{\hbar^2\hat{\bm k}^2}{2m^*} + \Delta_2(\bm r)
  \end{pmatrix},
  \label{eq:electron-hamiltonian}
\end{equation}
where $\hat{\bm k} = -i\nabla$ is measured in each layer from its own K point
$\bm\kappa_\pm$, $m^*$ is the valence-band effective mass, and $\Delta_D$ is the
interlayer potential difference induced by a perpendicular displacement field. Up to the
second harmonic shell~\cite{Mao2024}, the moir\'e potential and the tunneling take the form
\begin{align}
  \Delta_\ell(\bm r) &= 2V_1 \sum_{j=1,3,5} \cos\!\left(\bm G^{(1)}_j\cdot\bm r + s_\ell\,\phi\right)
     \notag \\
     &\quad + 2V_2 \sum_{j=1,3,5} \cos\!\left(\bm G^{(2)}_j\cdot\bm r\right), \label{eq:moire-pot} \\
  T(\bm r) &= w_1 \sum_{j=1}^{3} e^{-i\bm q^{(1)}_j\cdot\bm r}
            + w_2 \sum_{j=1}^{3} e^{-i\bm q^{(2)}_j\cdot\bm r}, \label{eq:moire-tun}
\end{align}
where $\bm G^{(n)}_j$ ($j = 1, 3, 5$) are the three $C_{3z}$-related
$n$th-shell moir\'e reciprocal-lattice vectors,
$s_{1,2} = \pm1$, and $\bm q^{(n)}_j$ are the $C_{3z}$-related momentum
transfers between the K points of the two layers in the $n$th shell.

For WSe$_2$, we fit the model parameters to first-principles band structures of
relaxed moir\'e supercells, matching both the dispersion and the topology of
the top three valence bands, whereas the MoTe$_2$ parameters are taken
from Ref.~\cite{Mao2024} (Table~\ref{tab:electrons}). As shown in
Fig.~\ref{fig:continuum-electrons}, the continuum model reproduces the
first-principles topmost valence band of both materials at all three twist
angles.

\begin{table}[t]
  \caption{Parameters of the K-valley continuum electronic model for twisted
  bilayer MoTe$_2$~\cite{Mao2024} and WSe$_2$.}
  \label{tab:electrons}
  \begin{ruledtabular}
  \begin{tabular}{lcc}
    & MoTe$_2$ & WSe$_2$ \\
    \hline
    Effective mass $m^*/m_e$ & $0.62$ & $0.43$ \\
    $V_1$, $V_2$ (meV) & $10.3$, $2.9$ & $5.94$, $-3.40$ \\
    $\phi$ & $-75^\circ$ & $90.1^\circ$ \\
    $w_1$, $w_2$ (meV) & $-7.8$, $6.9$ & $14.74$, $-6.73$ \\
  \end{tabular}
  \end{ruledtabular}
\end{table}

\section{Electron--phonon coupling}\label{sec:epc}

\begin{figure}[t]
  \centering
  \includegraphics[width=\columnwidth]{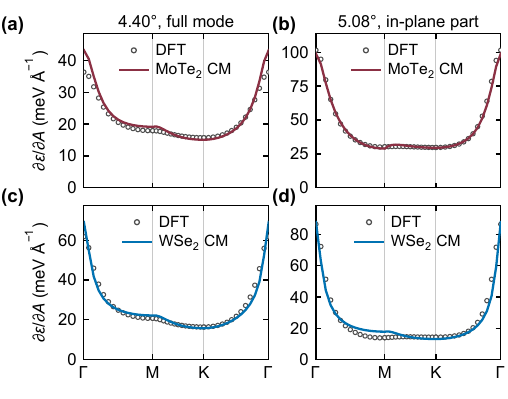}
  \caption{Fitting of the deformation-potential parameters to first-principles
  frozen-phonon calculations for twisted (a, b) MoTe$_2$ and (c, d) WSe$_2$.
  Each panel shows the derivative $\partial\varepsilon/\partial A$ of the top
  moir\'e valence-band dispersion along $\Gamma$--M--K--$\Gamma$ with respect to
  the mode amplitude $A$, where the open circles denote the DFT results and the
  solid curves show the continuum-model (CM) fits.
  (a, c) Full layer-breathing mode at $\theta = 4.40^\circ$.
  (b, d) In-plane component of the layer-breathing mode at $\theta = 5.08^\circ$,
  with the relative out-of-plane displacement set to zero.}
  \label{fig:deformation-fit}
\end{figure}

\subsection{Deformation potentials}\label{sec:ansatz}

Because a moir\'e supercell at small twist
angles contains hundreds to thousands of atoms, a first-principles calculation of the electron--phonon coupling at general phonon wave vectors $\bm q$ across the moir\'e
Brillouin zone is prohibitive. We therefore formulate the coupling within the
continuum models. An electron scattered from the Bloch state $|n,\bm k\rangle$
to $|m,\bm k+\bm q\rangle$ by the phonon mode $(\nu,\bm q)$ has the matrix element
\begin{equation}
  g_{mn\nu}(\bm k,\bm q) = \sqrt{\frac{\hbar}{\rho A_m\,\omega_{\nu\bm q}}}\;
  \langle m,\bm k+\bm q|\, H_{\mathrm{ep}}[\bm\phi_{\nu\bm q}]\, |n,\bm k\rangle ,
  \label{eq:gkq}
\end{equation}
where $\sqrt{\hbar/(\rho A_m\,\omega_{\nu\bm q})}$ is the zero-point amplitude of
the normalized phonon eigenmode $\bm\phi_{\nu\bm q}(\bm r)$ with effective mass
$\rho A_m/2$, and $H_{\mathrm{ep}}[\bm\phi_{\nu\bm q}]$ is the first-order change
of the electronic Hamiltonian per unit mode amplitude along $\bm\phi_{\nu\bm q}(\bm r)$.

In the continuum model, the lattice enters the electronic Hamiltonian through
the moir\'e potential $\Delta_\ell(\bm r)$ and the interlayer tunneling
$T(\bm r)$. Like the interlayer binding energy $W(\bm u^-, h^-)$, both are
governed by the local stacking $\bm u^-$ and the interlayer spacing $h^-$,
so the relative phonon modes $(\delta\bm u^-, \delta h^-)$ of
Sec.~\ref{sec:phonon-eom} couple directly to the electrons. Expanding the
Hamiltonian about the relaxed structure to first order in these fluctuations
gives
\begin{equation}
  H_{\mathrm{ep}} =
  \begin{pmatrix}
    \Delta_1^h\,\delta h^- + \bm\Delta_1^u\cdot\delta\bm u^- &
    T^h\,\delta h^- + \bm T^u\cdot\delta\bm u^- \\
    T^{h*}\,\delta h^- + \bm T^{u*}\cdot\delta\bm u^- &
    \Delta_2^h\,\delta h^- + \bm\Delta_2^u\cdot\delta\bm u^-
  \end{pmatrix},
  \label{eq:hep}
\end{equation}
where the deformation potentials $\Delta_\ell^h(\bm r)$ and
$\bm\Delta_\ell^u(\bm r)$ are the derivatives of the moir\'e potential in
layer $\ell$ with respect to $h^-$ and $\bm u^-$, and $T^h(\bm r)$ and
$\bm T^u(\bm r)$ are the corresponding derivatives of the interlayer tunneling.

The deformation potentials inherit the moir\'e periodicity and harmonic
structure of the static continuum potentials. Their Fourier coefficients are
constrained by the threefold rotation $C_{3z}$ and by the layer-exchange
symmetry, which interchanges the two layers under $\bm r \to -\bm r$. Layer
exchange fixes the intralayer deformation potentials of layer $2$ from those of
layer $1$ and requires the Fourier coefficients of $T^h$ to be real and
those of $\bm T^u$ to be purely imaginary. The $C_{3z}$ symmetry relates the
coefficients within each reciprocal-lattice shell and forbids a uniform
($\bm G = \bm 0$) intralayer coupling to relative in-plane sliding. However, on the
nonzero shells, symmetry leaves the direction of the vector couplings
$\bm\Delta_\ell^u$ and $\bm T^u$ open: components both parallel and
perpendicular to each wave vector are allowed.

To fix this direction, we note that in a small-angle twisted homobilayer
the electronic potentials depend on the lattice mainly through the local
stacking registry. The registry enters each harmonic through a phase factor
$e^{i(\bm g\cdot\bm u^- + \bm G_{\bm g}\cdot\bm r)}$, so a relative sliding
$\delta\bm u^-$ changes the harmonic in proportion to
$i(\bm g\cdot\delta\bm u^-)$, along the monolayer reciprocal-lattice vector
$\bm g$. Because the two layers are rotated in opposite senses, the moir\'e wave
vector $\bm G_{\bm g}$ is orthogonal to $\bm g$, and similarly the interlayer
momentum transfer $\bm q_\alpha$ is orthogonal to the monolayer K-point vector.
We refer to this as the transverse-sliding approximation: each harmonic couples
only to relative sliding perpendicular to its wave vector. Retaining the first
harmonic shell $\bm G_j$ of the intralayer potential and the three leading
momentum transfers $\bm q_\alpha$ of the interlayer tunneling, we therefore
approximate the deformation potentials as
\begin{align}
  \Delta_1^h(\bm r) &= \delta^h_0
     + \sum_{j=1}^{3} \left( \delta^h\, e^{i\bm G_j\cdot\bm r} + \mathrm{c.c.} \right), \\
  \bm\Delta_1^u(\bm r) &= \sum_{j=1}^{3}
     \left( \delta^u\, e^{i\bm G_j\cdot\bm r} + \mathrm{c.c.} \right) \hat{\bm G}_{j\perp}, \\
  T^h(\bm r) &= t^h \sum_{\alpha=1}^{3} e^{-i\bm q_\alpha\cdot\bm r}, \\
  \bm T^u(\bm r) &= -i\,t^u \sum_{\alpha=1}^{3} \hat{\bm q}_{\alpha\perp}\, e^{-i\bm q_\alpha\cdot\bm r},
  \label{eq:ansatz}
\end{align}
where $\hat{\bm G}_{j\perp} = \hat{\bm z}\times\hat{\bm G}_j$ and
$\hat{\bm q}_{\alpha\perp} = \hat{\bm z}\times\hat{\bm q}_\alpha$ are the unit
vectors obtained by rotating $\bm G_j$ and $\bm q_\alpha$ counterclockwise by
$90^\circ$. The coupling is thus parameterized by seven real numbers: the real
coefficients $\delta^h_0$, $t^h$, and $t^u$, together with the complex
coefficients $\delta^h$ and $\delta^u$. Here $\delta^h_0$ gives the uniform
shift of the layer energies with interlayer spacing, $\delta^h$ and $\delta^u$
control how out-of-plane breathing and in-plane stacking shear modulate the
intralayer moir\'e potential, and $t^h$ and $t^u$ govern the corresponding
modulations of the interlayer tunneling.

\subsection{First-principles frozen-phonon calculations}\label{sec:dft-epc}

To determine the deformation-potential parameters from
first principles, we consider a zone-center ($\bm q = \bm 0$) phonon mode $\nu$
frozen at a small amplitude $A$, defined as the largest relative displacement
between the two layers. This distortion preserves the moir\'e periodicity, so the
coupling $H_{\mathrm{ep}}$ can be evaluated within a single moir\'e unit cell. We
rescale the eigenmode $\bm\phi_{\nu\bm 0}$ to a unit largest relative displacement
and denote it by $\hat{\bm\phi}_{\nu\bm 0}$. By the Hellmann--Feynman theorem, the
diagonal matrix element of $H_{\mathrm{ep}}[\hat{\bm\phi}_{\nu\bm 0}]$ is given
directly by the first-order shift of the band energy $\varepsilon_{n\bm k}$ with
respect to $A$,
\begin{equation}
  \langle n,\bm k|\, H_{\mathrm{ep}}[\hat{\bm\phi}_{\nu\bm 0}]\, |n,\bm k\rangle
  = \left.\frac{\partial\varepsilon_{n\bm k}}{\partial A}\right|_{A=0}
  \simeq \frac{\varepsilon_{n\bm k}(+A) - \varepsilon_{n\bm k}(-A)}{2A},
  \label{eq:frozen-derivative}
\end{equation}
which differs from the diagonal electron--phonon matrix element at
$\bm q = \bm 0$ only by the zero-point amplitude and the normalization of the
mode profile. Because the first-principles and continuum calculations describe
the same displaced structure, comparing $\partial\varepsilon_{n\bm k}/\partial A$
between them requires only this common definition of $A$.

We start from the MLFF-relaxed moir\'e supercells and their
first-principles $\Gamma$-point phonon eigenmodes~\cite{Mao2024,Mao2026}. We
displace the atoms along the layer-breathing mode, as well as along its
in-plane component with $\delta h^- = 0$, by $\pm A$. From the DFT band
structures of the displaced supercells, we evaluate
$\partial\varepsilon_{\bm k}/\partial A$ for the top moir\'e valence band along
$\Gamma$--M--K--$\Gamma$. As shown by the open circles in
Fig.~\ref{fig:deformation-fit}, the resulting DFT derivatives are positive along
the entire path and peak sharply at $\Gamma$ for both the full mode and
its in-plane component in MoTe$_2$ and WSe$_2$~\cite{Mao2026}.

\subsection{Fitting of the deformation potentials}\label{sec:fit}

To fit the deformation potentials to these derivatives, we take the
lowest-energy layer-breathing mode from the DFT calculations and project its
atomic displacements onto the relative continuum fields $\delta\bm u^-(\bm r)$
and $\delta h^-(\bm r)$ by interpolating the relative displacement between the
metal atoms of the two layers over the moir\'e unit cell. The continuum and
first-principles calculations then probe the same relative lattice distortion.
Taking these fields as the rescaled mode $\hat{\bm\phi}_{\nu\bm 0}$, we perturb
the continuum Hamiltonian by $\pm A\,H_{\mathrm{ep}}[\hat{\bm\phi}_{\nu\bm 0}]$,
diagonalize it along $\Gamma$--M--K--$\Gamma$, and obtain the top-band derivative
$\partial\varepsilon_{\bm k}/\partial A$ from the same central difference.

To linear order, the in-plane and out-of-plane contributions enter
additively and can trade off against each other, so fitting the full mode alone
leaves their relative weight poorly constrained. We therefore determine the
seven parameters by a joint least-squares fit that includes both the full mode
at $\theta = 4.40^\circ$ and the in-plane component ($\delta h^- = 0$) at
$\theta = 5.08^\circ$ (Table~\ref{tab:vertex}). The two channels are taken at
different twist angles so that the angle-independent parameters represent a range of angles. As shown by the solid curves in Fig.~\ref{fig:deformation-fit}, the fitted model
reproduces the maximum at $\Gamma$ and the flat derivative between M and K in
both channels of both materials. The comparison across twist angles from
$3.48^\circ$ to $5.08^\circ$ is given in the Supplemental Material. In
both materials, the fitted $t^h$ has the opposite sign to the equilibrium
tunneling amplitude $w_1$, so interlayer hopping weakens as the layers separate,
while $|\delta^u|$ is three to four times larger than $|\delta^h|$ because the
intralayer moir\'e potential is highly sensitive to in-plane stacking shear.

\begin{table}[t]
  \caption{Deformation-potential parameters (in meV/\AA) of the continuum
  electron--phonon coupling for twisted bilayer MoTe$_2$ and WSe$_2$, obtained
  from joint fits to the first-principles frozen-phonon derivatives of the full
  layer-breathing mode and its in-plane component.}
  \label{tab:vertex}
  \begin{ruledtabular}
  \begin{tabular}{lcc}
    & MoTe$_2$ & WSe$_2$ \\
    \hline
    $\delta^h_0$ & $26.5$ & $-25.9$ \\
    $\delta^h$ & $48.9 - 30.2i$ & $32.4 + 37.3i$ \\
    $\delta^u$ & $168.0 + 5.67i$ & $-211.7 + 3.34i$ \\
    $t^h$ & $25.7$ & $-23.9$ \\
    $t^u$ & $11.4$ & $-22.6$ \\
  \end{tabular}
  \end{ruledtabular}
\end{table}

\subsection{Strength of the electron--phonon coupling}\label{sec:epc-properties}

\begin{figure}[t]
  \centering
  \includegraphics[width=\columnwidth]{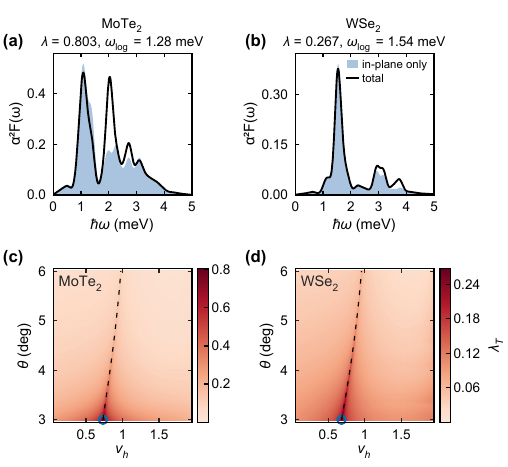}
  \caption{Electron--phonon coupling in twisted MoTe$_2$ and WSe$_2$ at $\Delta_D=0$
  and $T=0.1$~K.
  (a, b) Eliashberg spectral function $\alpha^2F(\omega)$ at $\theta=3^\circ$ with the chemical
  potential placed at the van Hove singularity. Black curves show the full coupling, and blue
  areas the result with the in-plane deformation potentials $\delta^u$ and $t^u$ alone. Their difference is the effect of the out-of-plane deformation potentials.
  (c, d) Coupling constant $\lambda_T(\theta,\nu_h)$ as a function of twist
  angle and hole filling. Blue circles mark the states shown in (a, b). Dashed
  curves show the van Hove filling $\nu_{\mathrm{VHS}}(\theta)$ of the bare top
  valence band.}
  \label{fig:epc-lambda}
\end{figure}

The fitted deformation potentials, together with the continuum phonon
eigenmodes $\bm\phi_{\nu\bm q}(\bm r)$, give the matrix elements
$g_{mn\nu}(\bm k,\bm q)$ for all phonon branches and wave vectors across the
moir\'e Brillouin zone. To characterize the resulting Fermi-surface
interaction, we compute the Eliashberg spectral function
\begin{multline}
  \alpha^2F(\omega) = \frac{1}{N_F N_k N_q} \sum_{mn\nu} \sum_{\bm k,\bm q}
  |g_{mn\nu}(\bm k,\bm q)|^2\, \delta(\hbar\omega - \hbar\omega_{\nu\bm q}) \\
  \times \delta(\varepsilon_{n\bm k} - \mu)\,
  \delta(\varepsilon_{m,\bm k+\bm q} - \mu),
  \label{eq:a2f}
\end{multline}
and the dimensionless coupling constant $\lambda = 2\int_0^\infty d\omega\, \alpha^2F(\omega)/\omega$, where $\mu$ is the chemical potential, $N_F = N_k^{-1}\sum_{n\bm k}\delta(\varepsilon_{n\bm k}-\mu)$ is the density of states per valley at $\mu$, and $N_k$ and $N_q$ are the numbers of sampled electron and phonon wave vectors. Because $N_F$ diverges at a van Hove singularity (VHS), we regularize the Fermi-surface average at $T = 0.1$~K, on the order of the experimental superconducting transition temperatures~\cite{Xia2025,Guo2025}. In both $\alpha^2F(\omega)$ and $N_F$, we replace each electronic delta function $\delta(\varepsilon - \mu)$ by the thermal weight
\begin{equation}
  -\frac{\partial f(\varepsilon - \mu)}{\partial\varepsilon}
  = \frac{1}{4 k_B T \cosh^2\!\bigl[(\varepsilon - \mu)/(2 k_B T)\bigr]},
\end{equation}
where $f(\varepsilon - \mu) = \bigl[e^{(\varepsilon-\mu)/(k_B T)} + 1\bigr]^{-1}$ is the Fermi--Dirac distribution, and denote the resulting coupling constant by $\lambda_T$. We evaluate these quantities on $51 \times 51$ meshes of $\bm k$ and $\bm q$ across the moir\'e Brillouin zone. The Fermi-surface weights are described in the Supplemental Material.

Figures~\ref{fig:epc-lambda}(a) and \ref{fig:epc-lambda}(b) show $\alpha^2F(\omega)$ for twisted MoTe$_2$ and WSe$_2$ at $\theta = 3^\circ$ and $\Delta_D = 0$ with the chemical potential at the VHS. The coupling comes almost entirely from low-energy moir\'e phonons: modes below $3$~meV supply about $90\%$ of $\lambda_T$, which reaches $0.80$ in MoTe$_2$ and $0.27$ in WSe$_2$. The spectral weight is distributed differently in the two materials. In MoTe$_2$, $\alpha^2F(\omega)$ has two peaks of comparable height near $1.1$ and $2.0$~meV, whereas in WSe$_2$ a single peak near $1.5$~meV dominates and the features near $3.0$ and $3.7$~meV are much weaker. The dominant low-energy peak in both materials arises almost entirely from the in-plane deformation potentials. In MoTe$_2$, the out-of-plane deformation potentials also couple to the phonons near $2.0$~meV and interfere constructively with the in-plane ones, raising this peak to the height of the first. In WSe$_2$, the out-of-plane coupling is weaker, and the higher-energy features remain small. The logarithmic average phonon energy $\hbar\omega_{\log}$, weighted by $\alpha^2F(\omega)/\omega$, is correspondingly low ($1.28$~meV in MoTe$_2$ and $1.54$~meV in WSe$_2$) and roughly doubles from $3^\circ$ to $6^\circ$ as the moir\'e reciprocal lattice expands. These phonons are nevertheless not slow compared with the carriers they bind. In MoTe$_2$ at $3^\circ$, $\hbar\omega_{\log}$ is nearly one fifth of the $7$~meV width of the top valence band, so pairing must be treated across the full moir\'e band rather than within a thin shell around the Fermi surface.

Across the $(\theta,\nu_h)$ plane [Figs.~\ref{fig:epc-lambda}(c) and \ref{fig:epc-lambda}(d)], $\lambda_T(\theta,\nu_h)$ tracks the Fermi-level density of states $N_F$ and peaks sharply along the van Hove trajectory $\nu_{\mathrm{VHS}}(\theta)$. The ridge coincides with the van Hove filling obtained independently from the bare band structure (dashed curves). Along this ridge, $\lambda_T$ falls from $0.80$ to $0.12$ in MoTe$_2$ and from $0.27$ to $0.07$ in WSe$_2$ between $3^\circ$ and $6^\circ$. This decrease reflects the rapid broadening of the top valence band, from $7$ to $70$~meV in MoTe$_2$ and from $22$ to $131$~meV in WSe$_2$ over the same range, which lowers $N_F$. The same mechanism accounts for most of the difference between the two materials: since MoTe$_2$ and WSe$_2$ have comparable deformation potentials and moir\'e phonon energies, the roughly threefold larger $\lambda_T$ of MoTe$_2$ at $3^\circ$ comes mainly from its threefold narrower top band.

\subsection{Enhancement of the coupling by a displacement field}\label{sec:epc-field}

\begin{figure}[t]
  \centering
  \includegraphics[width=\columnwidth]{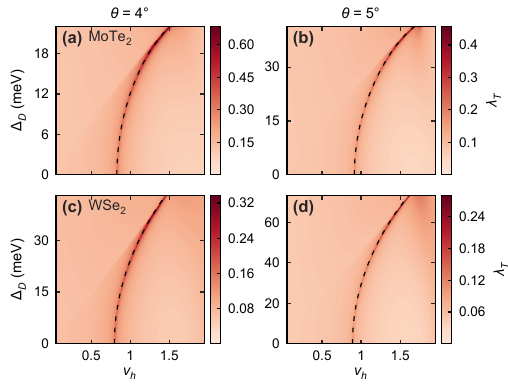}
  \caption{Coupling constant $\lambda_T(\Delta_D,\nu_h)$ at $T=0.1$~K as a function
  of the interlayer potential difference $\Delta_D$ and hole filling $\nu_h$ for twisted MoTe$_2$ in
  (a, b) and WSe$_2$ in (c, d) at $\theta=4^\circ$ in (a, c) and $5^\circ$ in
  (b, d), with each panel plotted on its own linear color scale. Dashed curves
  show the van Hove filling $\nu_{\mathrm{VHS}}(\Delta_D)$ of the bare top valence
  band, which the dark-red ridge follows.
  Each panel
  extends in $\Delta_D$ up to the value at which the three van Hove saddle points
  meet at a corner of the moir\'e Brillouin zone, $22$ and $41$~meV in
  MoTe$_2$ and $43$ and $73$~meV in WSe$_2$ at $4^\circ$ and $5^\circ$.
  Between computed values of $\Delta_D$, the maps are interpolated along the van Hove
  trajectory.}
  \label{fig:lambda-D}
\end{figure}

Because a perpendicular displacement field is routinely used to tune the
electronic structure and phase diagram of twisted TMDs, we next examine how the
interlayer potential difference $\Delta_D$ modifies the electron--phonon
coupling. We include $\Delta_D$ solely in the electronic Hamiltonian and neglect
any field-induced change of the lattice. Figure~\ref{fig:lambda-D} shows the
resulting coupling constant $\lambda_T(\Delta_D,\nu_h)$ for twisted MoTe$_2$ and
WSe$_2$ at $\theta = 4^\circ$ and $5^\circ$. In both materials and at both twist
angles, the ridge of large $\lambda_T$ follows the van Hove trajectory
$\nu_{\mathrm{VHS}}(\Delta_D)$ of the bare band structure (dashed curves) toward higher hole fillings as $\Delta_D$
increases, while the coupling along this ridge rises sharply and peaks near the
high-field end of the trajectory.

This field-induced enhancement comes from two cooperative effects. At
$\Delta_D = 0$, the three $C_{3z}$-related van Hove saddle points of the top
valence band lie at the M points of the moir\'e Brillouin zone and give a
logarithmic divergence in the density of states. With increasing $\Delta_D$,
they migrate toward a corner $\kappa$ of the moir\'e Brillouin zone until the
band curvature at $\kappa$ changes sign at a critical value
$\Delta_{D,\mathrm{touch}}$, where the three saddle points merge into a
higher-order monkey saddle~\cite{Yuan2020}. The resulting
$|E - E_{\mathrm{VHS}}|^{-1/3}$ power-law singularity strongly amplifies the
density of states. At the same time, the displacement field polarizes the top
valence band onto a single layer, which shifts the weight of the
electron--phonon matrix elements toward the intralayer coupling channel. Because
intralayer coupling is stronger than interlayer tunneling modulation, layer
polarization further boosts $\lambda_T$. As we show in Sec.~\ref{sec:sc}, this
combined enhancement at finite displacement field allows the phonon-mediated
attraction to overcome screened Coulomb repulsion.

\section{Superconductivity}\label{sec:sc}

\subsection{Full-bandwidth Eliashberg equations}\label{sec:eliashberg}

We now examine how the phonon-mediated attraction competes with the screened
Coulomb repulsion to produce superconductivity. In conventional metals,
electronic energies exceed phonon energies by two to three orders of magnitude.
Weak-coupling BCS theory exploits this separation by restricting pairing to a
thin shell around the Fermi level, within which the density of states is
constant. Retardation then reduces the instantaneous Coulomb repulsion to a
weak static pseudopotential~\cite{Morel1962}.

In twisted TMDs, this separation breaks down for three reasons. First, the
moir\'e valence band is narrow. In MoTe$_2$ at $\theta = 4^\circ$ and
$\Delta_D = 20$~meV, the top band is $W = 26$~meV wide, while
$\hbar\omega_{\log}$ at the van Hove filling is $1.7$~meV. The logarithm
$\ln(W/\hbar\omega_{\log})$ that controls Coulomb retardation is therefore
below three, much smaller than in simple metals. The competition between phonon
attraction and Coulomb repulsion must then be resolved explicitly in frequency
and momentum, rather than absorbed into a single parameter. Second,
superconductivity emerges near the van Hove filling, where the density of
states varies on the scale of the phonon energies, so no shell of constant
density of states exists. Third, the coupling is strong, with
$\lambda_T = 0.68$ at the same point, so phonon dressing substantially renormalizes the
quasiparticle mass and shifts the band energies where the density of states is
most sensitive~\cite{McMillan1968,Allen1975}.

We therefore solve the full-bandwidth Eliashberg equations on the
imaginary-frequency axis, retaining all states of the top valence band and the
full momentum dependence of the interactions~\cite{Marsiglio2020}. This
formulation treats the retarded attraction, the mass renormalization,
and the band-energy shift on an equal footing. Because of spin--valley locking,
Cooper pairs form between time-reversed holes at $\bm k$ in valley K and
$-\bm k$ in valley K$'$ with opposite spins. Within the top valence band, these
pairs experience both a phonon-mediated attraction and a screened Coulomb
repulsion. On the Matsubara axis (with $\hbar = 1$), phonon exchange generates
the retarded attractive kernel
\begin{equation}
  V_{\mathrm{ph}}(\bm k,\bm k';\omega_n-\omega_{n'}) = \sum_\nu
  \frac{2\omega_{\nu\bm q}\,|g_\nu(\bm k,\bm k')|^2}
       {(\omega_n-\omega_{n'})^2+\omega_{\nu\bm q}^2} ,
  \label{eq:phonon-kernel}
\end{equation}
where $g_\nu(\bm k,\bm k') \equiv g_{11\nu}(\bm k,\bm k'-\bm k)$ is the
intraband electron--phonon matrix element within the top valence band for a
phonon of branch $\nu$ and momentum $\bm q = \bm k' - \bm k$, and
$\omega_n = (2n+1)\pi k_B T$ are the fermionic Matsubara frequencies. The
repulsion starts from the Coulomb interaction screened by symmetric metallic
gates at distance $d$ above and below the bilayer,
\begin{equation}
  V_0(\bm q + \bm G) = \frac{2\pi e^2 \tanh(|\bm q + \bm G|d)}{\epsilon_{\mathrm r}\,|\bm q + \bm G|},
\end{equation}
where $\bm G$ is a moir\'e reciprocal-lattice vector and
$\epsilon_{\mathrm r}$ is the background dielectric constant. The
$\bm q + \bm G = \bm 0$ component is removed by charge neutrality, and we set
$d = 10$~nm and $\epsilon_{\mathrm r} = 10$ throughout. The electrons of
the moir\'e valence bands screen this interaction further. Within the static RPA, the screened interaction is the matrix
$V_{\mathrm{scr}}(\bm q) = \bigl[V_0^{-1}(\bm q) - \Pi(\bm q)\bigr]^{-1}$ in
the basis of moir\'e reciprocal-lattice vectors. The static polarization
includes the top $N_b = 10$ valence bands of both valleys in the
valley-degenerate normal state and reads
\begin{multline}
  \Pi_{\bm G\bm G'}(\bm q) = \frac{2}{A_m N_k} \sum_{n,m=1}^{N_b} \sum_{\bm k}
  \frac{f_{n\bm k} - f_{m,\bm k+\bm q}}{\varepsilon_{n\bm k} - \varepsilon_{m,\bm k+\bm q}} \\
  \times F^{nm}_{\bm G}(\bm k,\bm k+\bm q)\,
  F^{nm*}_{\bm G'}(\bm k,\bm k+\bm q),
  \label{eq:rpa-pi}
\end{multline}
where $f_{n\bm k}$ is the zero-temperature occupation factor and
$F^{nm}_{\bm G}(\bm k,\bm k') = \langle u_{n\bm k} | e^{-i\bm G\cdot\bm r} | u_{m\bm k'} \rangle$
is the K-valley Bloch form factor. The sum contains both the intraband
polarizability of the partially filled top band ($n = m = 1$) and its interband
transitions to the nine fully occupied remote bands below. Projecting
$V_{\mathrm{scr}}(\bm q)$ onto the Cooper channel of the top band gives the
static repulsive kernel
\begin{equation}
  V_C(\bm k,\bm k') = \frac{1}{A_m} \sum_{\bm G,\bm G'}
  V_{\mathrm{scr},\bm G\bm G'}(\bm q)\,
  F^{11*}_{\bm G}(\bm k,\bm k')\,F^{11}_{\bm G'}(\bm k,\bm k'),
  \label{eq:vc-kernel}
\end{equation}
with $\bm q = \bm k' - \bm k$.

Using $V_{\mathrm{ph}}$ and $V_C$, we formulate the full-bandwidth
Eliashberg equations on the Matsubara axis. Although the logarithm
$\ln(W/\hbar\omega_{\log})$ is too small for strong Coulomb retardation, the
ratio $\hbar\omega_{\log}/W \approx 0.07$ is still small enough to suppress
vertex corrections. We therefore adopt the Migdal approximation, in which the
Nambu self-energy is described by the mass renormalization function
$Z(\bm k,i\omega_n)$, the band-energy shift $\chi(\bm k,i\omega_n)$, and
the anomalous self-energy $\phi(\bm k,i\omega_n)$. They satisfy the coupled
equations
\begin{align}
  Z &= 1 + \frac{k_BT}{N_k\,\omega_n}
    \sum_{\bm k',n'} V_{\mathrm{ph}}\,\frac{\omega_{n'}Z'}{E'^2} , \\
  \chi &= -\frac{k_BT}{N_k}
    \sum_{\bm k',n'} V_{\mathrm{ph}}\,\frac{\xi'+\chi'}{E'^2} , \\
  \phi &= \frac{k_BT}{N_k}\sum_{\bm k',n'}
  \bigl[ V_{\mathrm{ph}} - V_C(\bm k,\bm k')\,\Theta(W-|\omega_{n'}|) \bigr]
  \frac{\phi'}{E'^2} ,
  \label{eq:gap-equation}
\end{align}
where unprimed and primed quantities are evaluated at $(\bm k,i\omega_n)$ and
$(\bm k',i\omega_{n'})$, $E^2 = (\omega_n Z)^2 + (\xi+\chi)^2 + \phi^2$, and
$\xi = \varepsilon_{\bm k} - \mu$ is the band energy measured from the chemical
potential. The step function $\Theta$ restricts the static repulsion to
Matsubara frequencies below the bandwidth $W$, and the Matsubara sums run up to
$4W$. In these equations, $V_C(\bm k,\bm k')$ enters only the pairing
equation~(\ref{eq:gap-equation}): its contribution to $Z$ vanishes because the
summand is odd in $\omega_{n'}$, while the static exchange shift in $\chi$ at
charge neutrality is already contained in the first-principles-fitted band
$\varepsilon_{\bm k}$ and we neglect its change upon hole doping.

The superconducting gap function is defined as
$\Delta(\bm k,i\omega_n) = \phi(\bm k,i\omega_n)/Z(\bm k,i\omega_n)$, and in the
results below we quote $Z(\bm k)$, $\chi(\bm k)$, and $\Delta(\bm k)$ at the
lowest Matsubara frequency $\omega_0 = \pi k_B T$. At each temperature, $\mu$ is
adjusted so that the dressed holes keep the prescribed filling,
\begin{equation}
  \nu_h = 1 + \frac{2k_BT}{N_k}\sum_{\bm k,n}\frac{\xi+\chi}{E^2} ,
\end{equation}
counted over both valleys. Below $T_c$, this filling also depends on $\phi$
through $E^2$.

\subsection{Superconducting state below the transition}\label{sec:below-tc}

\begin{figure*}[t]
  \centering
  \includegraphics[width=\textwidth]{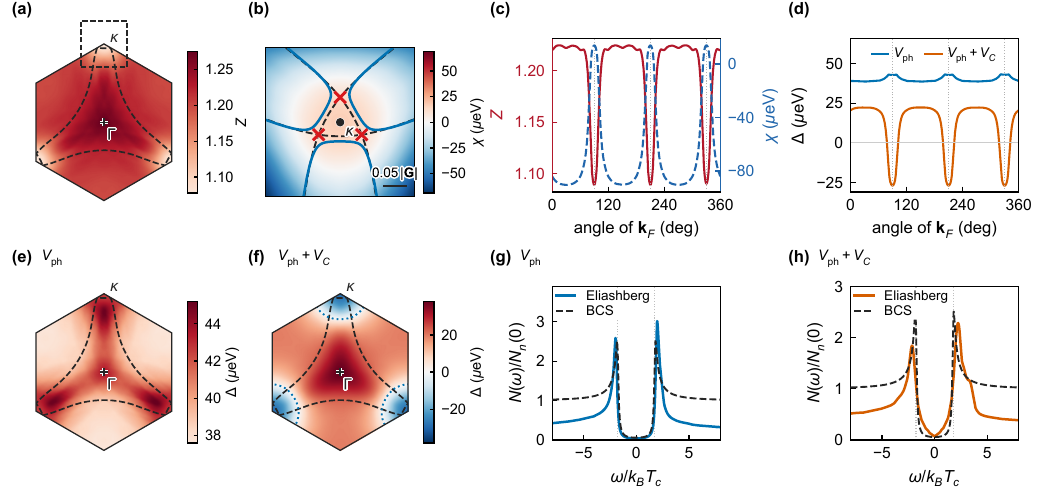}
  \caption{Superconducting state of twisted MoTe$_2$ at $\theta=3.5^\circ$ and
  $\Delta_D=12.75$~meV at the bare van Hove filling, obtained from the nonlinear
  full-bandwidth Eliashberg equations at $T=0.1\,T_c$ for the phonon-mediated
  interaction alone ($V_{\mathrm{ph}}$, $T_c=262$~mK) and together with the screened
  Coulomb repulsion ($V_{\mathrm{ph}} + V_C$, $T_c=148$~mK). All Matsubara quantities are
  evaluated at the lowest Matsubara frequency.
  (a) Distribution of $Z$ across the moir\'e Brillouin zone.
  (b) Enlarged view of $\chi$ near $\kappa$ inside the dashed box of (a). The
  blue solid curve shows the dressed Fermi surface, the black dashed curve
  shows the bare Fermi surface at the van Hove energy passing through the three
  saddle points marked by red crosses, and the black dot marks $\kappa$.
  (c) Mass renormalization $Z$, shown by the dark-red solid curve on the left axis, and
  band shift $\chi$, shown by the dark-blue dashed curve on the right axis, along
  the dressed Fermi surface $\varepsilon_{\bm k}+\chi=\mu$ as a function of the
  polar angle of $\bm k_F$ about $\Gamma$. Vertical dotted lines in (c) and (d) mark the
  directions of the zone corners $\kappa$. Results are shown for $V_{\mathrm{ph}} + V_C$ and
  agree with $V_{\mathrm{ph}}$ to within $0.01$ in $Z$ and $0.3$~\textmu eV in $\chi$.
  (d) Superconducting gap $\Delta=\phi/Z$ along the dressed Fermi surface for
  both cases.
  (e, f) Distribution of $\Delta$ across the moir\'e Brillouin zone, with blue
  dotted curves in (f) marking the nodal lines $\Delta=0$.
  (g, h) Quasiparticle density of states $N(\omega)/N_n(0)$ obtained by Pad\'e
  continuation with a broadening of $0.1\,k_BT_c$, shown by the solid curves
  and normalized by the zero-energy normal-state value $N_n(0)$. The black
  dashed curves show the BCS density of states for a uniform gap
  $\Delta=1.764\,k_BT_c$, with vertical dotted lines marking
  $\pm1.764\,k_BT_c$.
  In (a), (e), and (f), the black dashed curves denote the bare Fermi surface at the
  van Hove energy. Each map is plotted on its own color scale, symmetric about zero
  for the signed quantities in (b) and (f).}
  \label{fig:eliashberg-point}
\end{figure*}

We first solve these nonlinear equations well below the transition, at
$T = 0.1\,T_c$ and fixed carrier density. As a representative case, we take
twisted MoTe$_2$ at $\theta = 3.5^\circ$ and $\Delta_D = 12.75$~meV at the bare
van Hove filling. Figure~\ref{fig:eliashberg-point} compares the solutions with
the phonon-mediated attraction alone ($V_{\mathrm{ph}}$, $T_c = 262$~mK) and
with the screened Coulomb repulsion included ($V_{\mathrm{ph}} + V_C$,
$T_c = 148$~mK). Both depart from BCS theory in three ways: in the normal-state
self-energies, in the gap, and in the quasiparticle spectrum.

In the normal state, BCS theory neglects self-energies, and isotropic
Eliashberg theory assumes a uniform mass enhancement $Z \approx 1 + \lambda$
with no band shift. In our solution, both depend strongly on momentum
[Figs.~\ref{fig:eliashberg-point}(a) and \ref{fig:eliashberg-point}(c)]. The
band shift $\chi(\bm k)$ varies along the Fermi surface by about
$100$~\textmu eV, more than twice the gap, from $-90$~\textmu eV away from
$\kappa$ to $+14$~\textmu eV near the van Hove saddle points. At fixed carrier
density, this nonuniform shift reshapes the Fermi surface around the $\kappa$
corners [Fig.~\ref{fig:eliashberg-point}(b)]. Since the filling is that of the
bare van Hove singularity, the saddle points of the bare band lie at the
chemical potential. The self-energy lifts those of the dressed band to about
$15$~\textmu eV above it and so detunes the Fermi surface from the van Hove
singularity. The mass renormalization also varies most near the saddle
points, dipping to $Z(\bm k) = 1.09$ along the $\kappa$ directions, where the
Fermi surface comes closest to them, and rising to $1.22$ midway between these
directions. Its Fermi-surface average, about $1.17$, stays well below the
isotropic estimate $1 + \lambda_T$, because $\lambda_T$ samples the sharp van
Hove peak at the Fermi level, whereas the dynamical self-energy averages the
density of states over the phonon energy scale.

The momentum dependence of $Z(\bm k)$ carries over to the gap
$\Delta(\bm k) = \phi(\bm k)/Z(\bm k)$ [Figs.~\ref{fig:eliashberg-point}(d),
\ref{fig:eliashberg-point}(e), and \ref{fig:eliashberg-point}(f)]. With phonons
alone, $\Delta(\bm k)$ keeps one sign and peaks at $43$~\textmu eV along the
$\kappa$ directions, where $Z(\bm k)$ is smallest, against $40$~\textmu eV in
between. Its Fermi-surface average gives $2\langle|\Delta|\rangle/(k_B T_c) = 3.73$,
above both the BCS value $3.53$ and the isotropic strong-coupling estimate
$3.57$ for a constant density of states at the same
$T_c/\omega_{\log}$~\cite{Carbotte1990}. Once the screened Coulomb
repulsion is included, the gap changes sign along the Fermi surface to reduce
the repulsion felt by the pairs. It stays near $+22$~\textmu eV over most of
the Fermi surface but reaches $-27$~\textmu eV near the $\kappa$ corners,
crossing zero six times around the pocket. Because the displacement field
breaks the inversion symmetry that separates $s$- and $f$-wave-like gaps at
$\Delta_D = 0$, these nodes are not protected by symmetry, and the
Fermi-surface average of $\Delta(\bm k)$ remains finite. The gap is thus far
from uniform: $2\Delta_{\max}/(k_B T_c) = 4.2$ near the $\kappa$ corners,
against $2\langle|\Delta|\rangle/(k_B T_c) = 2.37$ on average.

Both the self-energy renormalization and the gap anisotropy appear
directly in the quasiparticle density of states $N(\omega)/N_n(0)$, which can
be probed by tunneling spectroscopy [Figs.~\ref{fig:eliashberg-point}(g) and
\ref{fig:eliashberg-point}(h)]. We obtain it by continuing $Z$, $\chi$, and
$\phi$ at each momentum to real frequency with $N$-point Pad\'e approximants
and summing the dressed spectral function over momentum~\cite{Vidberg1977}.
With phonons alone, the spectrum has a full gap, with coherence peaks at
$\pm 2.0\,k_B T_c$, above the BCS value $\pm 1.764\,k_B T_c$ for the same $T_c$.
With the Coulomb repulsion, excitations near the gap nodes fill the subgap
region into a V shape. The coherence peaks move further out, to about
$\pm 2.2\,k_B T_c$, set by the maximum gap near the $\kappa$ corners rather
than by the average gap. In both cases, unlike the symmetric BCS spectrum, the
spectrum is particle--hole asymmetric, with the stronger coherence peak at
positive energy, and $N(\omega)/N_n(0)$ falls well below unity at higher
energies. Both features come from the van Hove singularity, which the phonon
self-energy places just above the chemical potential, within the scale of the
gap. The normal-state density of states therefore varies strongly across the
pairing window.

\subsection{Phase diagram at zero displacement field}\label{sec:phase-diagram}

\begin{figure}[t]
  \centering
  \includegraphics[width=\columnwidth]{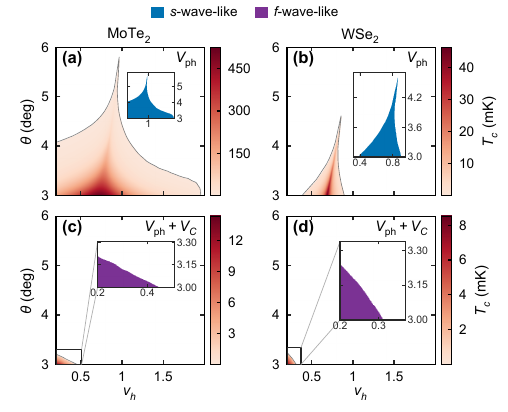}
  \caption{Superconducting transition temperature $T_c$ as a function of twist
  angle $\theta$ and hole filling $\nu_h$ at $\Delta_D=0$, obtained from the
  linearized full-bandwidth Eliashberg equations.
  (a, b) Results with the phonon-mediated attraction alone ($V_{\mathrm{ph}}$) for
  twisted MoTe$_2$ and WSe$_2$.
  (c, d) Results including the RPA-screened Coulomb interaction
  ($V_{\mathrm{ph}} + V_C$).
  Each panel uses its own linear color scale, with white regions indicating
  $T_c < 2$~mK. The filling axis starts at $\nu_h = 0.2$, below which the
  Fermi pocket becomes too shallow for the linearized equations with Coulomb
  repulsion.
  The insets show the symmetry of the leading pairing channel at $T_c$ across
  the superconducting region, with the boxed areas in (c, d) enlarged for
  clarity.}
  \label{fig:tc-theta-nu}
\end{figure}

Beyond this single point, we map $T_c$ and the pairing symmetry across twist
angles, hole fillings, and displacement fields. This requires only the onset of
pairing, where the equations can be linearized. Close to $T_c$, the anomalous
self-energy $\phi$ is infinitesimal and can be dropped from $E^2$, so the gap
equation reduces to the linear eigenvalue problem
\begin{equation}
  \lambda\,\phi = \frac{k_BT}{N_k}\sum_{\bm k',n'}
  \frac{V_{\mathrm{ph}} - V_C(\bm k,\bm k')\,\Theta(W-|\omega_{n'}|)}
  {(\omega_{n'} Z')^2 + (\xi'+\chi')^2}\,\phi' ,
  \label{eq:linearized-gap}
\end{equation}
where $Z'$, $\chi'$, and $\mu$ are determined self-consistently in the normal
state ($\phi = 0$). We define $T_c$ as the temperature at which the leading
eigenvalue $\lambda$ reaches $1$, searched between $2$~mK and $10$~K. The
corresponding eigenvector gives the momentum structure of the gap
$\Delta(\bm k,i\omega_n) = \phi(\bm k,i\omega_n)/Z(\bm k,i\omega_n)$ at $T_c$.
At $\Delta_D = 0$, we classify the pairing channels by their behavior under the
threefold rotation $C_{3z}$ and the momentum inversion $\bm k \to -\bm k$,
which together act as a sixfold rotation of the moir\'e Brillouin zone. An
$s$-wave-like gap is invariant under both operations. An $f$-wave-like gap is
invariant under $C_{3z}$ but changes sign under $\bm k \to -\bm k$, so it takes
opposite signs at the two inequivalent corners $\kappa$ and $\kappa'$. Gaps with $p$- and $d$-wave-like symmetry carry angular momentum $\pm 1$ and $\pm 2$ under the sixfold
rotation.

We begin with the phonon-mediated attraction alone at $\Delta_D = 0$
[Figs.~\ref{fig:tc-theta-nu}(a) and \ref{fig:tc-theta-nu}(b)]. As expected from
$\lambda_T(\theta,\nu_h)$, the highest transition temperatures lie along the
van Hove ridge $\nu_{\mathrm{VHS}}(\theta)$. In twisted MoTe$_2$, $T_c$ on this
ridge reaches $0.53$~K at $\theta = 3^\circ$ and falls rapidly with twist
angle, as the widening top band lowers the van Hove density of states and the
coupling. Away from the ridge, the attraction supports superconductivity across
the entire band at $3^\circ$. At larger angles, the
superconducting dome narrows toward $\nu_{\mathrm{VHS}}$ and survives up to
$\theta \approx 5.8^\circ$. In twisted WSe$_2$, the top band at $3^\circ$ is roughly three times wider than in MoTe$_2$, so its density of states and
coupling are much smaller. Although its phonon frequencies are higher, $T_c$
peaks at only $47$~mK at $3^\circ$, and superconductivity stays near the van
Hove filling for $\theta \lesssim 4.6^\circ$. In both materials, the purely
attractive phonon kernel gives an $s$-wave-like leading gap throughout the
superconducting region.

The RPA-screened Coulomb interaction changes both the extent of
superconductivity and its pairing symmetry [Figs.~\ref{fig:tc-theta-nu}(c) and
\ref{fig:tc-theta-nu}(d)]. It suppresses superconductivity across almost the
entire $(\theta,\nu_h)$ plane and removes it completely along the van Hove
ridge, where $V_{\mathrm{ph}}$ alone gives the highest $T_c$. A transition
above $2$~mK survives only for $\theta \leq 3.2^\circ$ and low hole fillings
$\nu_h \leq 0.45$, near the top of the band, where the maximum $T_c$ drops to
$14$~mK in MoTe$_2$ and $8.5$~mK in WSe$_2$. Across this surviving region, the
leading gap is $f$-wave-like rather than $s$-wave-like.

\subsection{Phonon-driven \texorpdfstring{$f$-wave-like}{f-wave-like} pairing}\label{sec:f-wave}

\begin{figure}[t]
  \centering
  \includegraphics[width=\columnwidth]{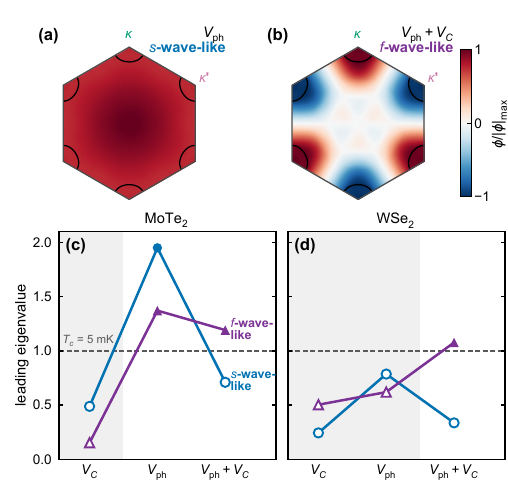}
  \caption{Competition between the $s$-wave-like and $f$-wave-like pairing channels at
  $\theta=3^\circ$, $\nu_h=0.2$, and $\Delta_D=0$.
  (a, b) Normalized leading eigenvectors of the linearized gap equation at
  $T_c$ and the lowest Matsubara frequency for twisted MoTe$_2$ in the moir\'e
  Brillouin zone of one valley, obtained with $V_{\mathrm{ph}}$ where the $s$-wave-like
  channel leads (a) and with $V_{\mathrm{ph}} + V_C$ where the $f$-wave-like channel leads (b).
  Black contours mark the Fermi surface, which consists of isolated hole
  pockets around the two inequivalent zone corners $\kappa$ and $\kappa'$.
  (c, d) Leading eigenvalues $\lambda_s$ and $\lambda_f$ of the linearized gap
  equation at $T=5$~mK for twisted MoTe$_2$ (c) and WSe$_2$ (d), shown by blue
  circles for the $s$-wave-like channel and purple triangles for the $f$-wave-like
  channel across $V_C$, $V_{\mathrm{ph}}$, and $V_{\mathrm{ph}} + V_C$. The horizontal dashed line
  marks $\lambda = 1$ corresponding to $T_c = 5$~mK,
  with filled and open symbols denoting eigenvalues above and below $1$,
  respectively. Gray shading marks the interaction regimes where neither
  channel reaches $1$.}
  \label{fig:pairing-channels}
\end{figure}

To understand why the surviving superconductivity at $\Delta_D = 0$ switches
from $s$-wave-like to $f$-wave-like once Coulomb repulsion is included, we
examine the competing pairing channels at $\theta = 3^\circ$ and $\nu_h = 0.2$.
With phonons alone, the interaction kernel $V_{\mathrm{ph}}(\bm k, \bm k')$ is
attractive for every pair of momenta, so the leading eigenmode maintains a
uniform sign across the entire Brillouin zone and is $s$-wave-like
[Fig.~\ref{fig:pairing-channels}(a)]. The next leading channel is
$f$-wave-like: its order parameter alternates in sign between the inequivalent
zone corners $\kappa$ and $\kappa'$, with nodal lines along the
$\Gamma$--$\mathrm{M}$ directions, the form taken by the leading solution once
the Coulomb repulsion is included [Fig.~\ref{fig:pairing-channels}(b)]. Near
the van Hove filling, these nodal lines pass directly through the saddle points
where the density of states peaks, so the $f$-wave-like channel benefits little
from the singularity and remains far weaker than the $s$-wave-like channel. However, at
low hole fillings near the band top ($\nu_h = 0.2$), the Fermi surface
shrinks into isolated hole pockets centered at $\kappa$ and $\kappa'$, well
away from the nodal lines. Moreover, the Bloch states on the $\kappa$ and
$\kappa'$ pockets reside predominantly on opposite layers, with $83\%$ of their
weight on one layer in MoTe$_2$ and $78\%$ in WSe$_2$. Because the dominant
deformation-potential coupling is intralayer, phonon exchange scatters Cooper
pairs primarily within the same kind of pocket rather than between $\kappa$ and
$\kappa'$. With weak inter-pocket phonon coupling, reversing the relative sign
of the order parameter between $\kappa$ and $\kappa'$ costs little phonon
pairing energy. Even with $V_{\mathrm{ph}}$ alone, the $f$-wave-like channel is
therefore a close competitor to the $s$-wave-like channel, and in MoTe$_2$ both
eigenvalues already exceed $1$ at $T = 5$~mK.
A similar near-degeneracy between $s$- and $f$-wave pairing appears for
acoustic phonons in graphene, where it follows from the separate
spin rotation symmetry of each valley~\cite{WuF2019,Chou2021,Chou2022}. In
twisted TMDs, spin--valley locking removes this symmetry, and the
near-degeneracy instead comes from the layer polarization of the $\kappa$ and
$\kappa'$ pockets.

Including the screened Coulomb repulsion shifts the leading instability
to the $f$-wave-like state, as shown by comparing the eigenvalues across
$V_C$, $V_{\mathrm{ph}}$, and $V_{\mathrm{ph}} + V_C$ in
Figs.~\ref{fig:pairing-channels}(c) and \ref{fig:pairing-channels}(d). On its
own, the RPA-screened Coulomb interaction cannot drive a transition in either
material, with all eigenvalues of $V_C$ alone remaining well below $1$ inside
the gray shaded region. Unlike the intralayer-dominated phonon attraction, the
long-range screened Coulomb repulsion scatters Cooper pairs with comparable
strength within and between the $\kappa$ and $\kappa'$ pockets. When combined
with phonons in $V_{\mathrm{ph}} + V_C$, its large momentum-averaged repulsion
acts in full on the sign-uniform $s$-wave-like channel and drives
$\lambda_s$ well below $1$ in both materials. By contrast, because the
$f$-wave-like order parameter takes opposite signs on the $\kappa$ and
$\kappa'$ pockets and averages to zero over the Fermi surface, the intra- and
inter-pocket Coulomb repulsions nearly cancel in the $f$-wave-like channel. In
MoTe$_2$, the phonon-driven $\lambda_f$ suffers only a mild reduction from this
small residual repulsion and remains above $1$ once the $s$-wave-like
competitor is eliminated. In WSe$_2$, the inter-pocket Coulomb repulsion
slightly exceeds the intra-pocket repulsion, acting as a weak net attraction in
the sign-changing $f$-wave-like channel. Thus, although neither $V_C$ nor
$V_{\mathrm{ph}}$ alone reaches $1$ at $\nu_h = 0.2$ in WSe$_2$, their
combination pushes $\lambda_f$ above $1$ and produces the $f$-wave-like
superconducting pocket at low fillings.

\subsection{Phase diagram with a displacement field}\label{sec:phase-diagram-D}

\begin{figure*}[t]
  \centering
  \includegraphics[width=\textwidth]{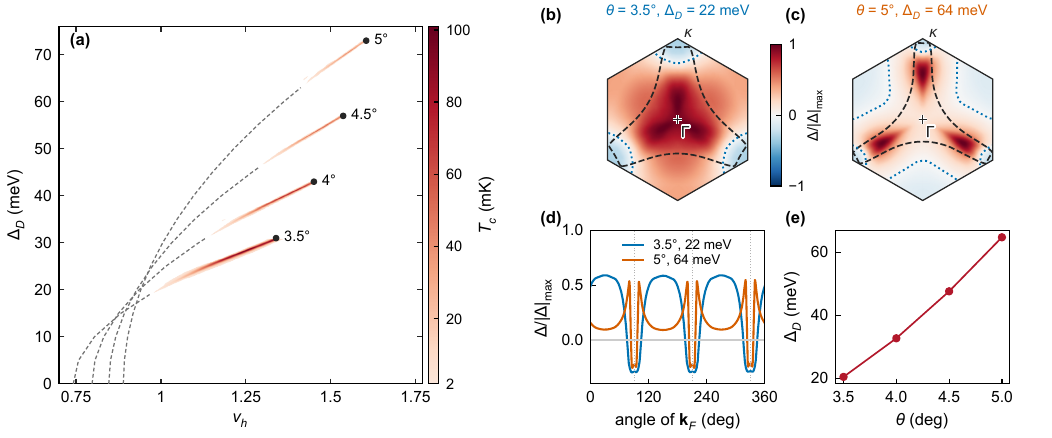}
  \caption{Superconductivity of twisted WSe$_2$ at finite displacement field,
  with $V_{\mathrm{ph}} + V_C$.
  (a) Transition temperature $T_c$ as a function of hole filling $\nu_h$ and
  interlayer potential difference $\Delta_D$ for $\theta=3.5^\circ$, $4^\circ$,
  $4.5^\circ$, and $5^\circ$ on a common color scale. Regions with
  $T_c<2$~mK are left blank. Dashed curves trace the bare van Hove filling
  $\nu_{\mathrm{VHS}}(\Delta_D)$ up to the onset of superconductivity, and black
  dots mark the field at which the three saddle points meet at $\kappa$,
  labeled by the twist angle.
  (b, c) Representative normalized leading gaps $\Delta(\bm k)$ at $T_c$ and
  the lowest Matsubara frequency across the moir\'e Brillouin zone, shown for
  $\theta=3.5^\circ$, $\Delta_D=22$~meV, and $\nu_h=1.05$ with $T_c=3.6$~mK (b)
  and for $\theta=5^\circ$, $\Delta_D=64$~meV, and $\nu_h=1.43$ with
  $T_c=2.8$~mK (c). Black dashed curves mark the Fermi surface, and blue dotted
  curves indicate the nodal lines $\Delta=0$.
  (d) Gap profiles of (b) and (c) along the Fermi surface as a function of the
  polar angle of $\bm k_F$ about $\Gamma$, with vertical dotted lines marking
  the directions of the zone corners $\kappa$.
  (e) Interlayer potential difference $\Delta_D$ at which superconductivity
  emerges, defined by $T_c = 5$~mK, as a function of twist angle $\theta$.}
  \label{fig:tc-D-nu}
\end{figure*}

We next turn to superconductivity at finite displacement field. Because the finite-field phase diagram of twisted
MoTe$_2$ involves two distinct superconducting states and is comparatively
complex, we focus here on twisted WSe$_2$ to examine the field-induced
superconducting state in detail. Figure~\ref{fig:tc-D-nu}(a) shows the
resulting $(\nu_h, \Delta_D)$ phase diagrams from $\theta = 3.5^\circ$ to
$5^\circ$ on a common color scale. Although screened Coulomb repulsion
eliminates pairing along the van Hove line at $\Delta_D = 0$, applying a
displacement field restores superconductivity near the van Hove singularity.
Increasing $\Delta_D$ drives the three van Hove saddle points toward the
$\kappa$ corner and polarizes the holes onto a single layer, which enhances
both the density of states and the intralayer electron--phonon coupling until
the phonon attraction overcomes the screened repulsion. Superconductivity
thus emerges in a narrow strip that continues the bare van Hove filling
$\nu_{\mathrm{VHS}}(\Delta_D)$ (dashed curves), within a window of fields just
below the critical value at which the three saddle points merge at $\kappa$
(black dots). This localization near the van Hove singularity at finite field
agrees with experimental observations in twisted WSe$_2$~\cite{Guo2025}. As the
twist angle increases from $3.5^\circ$ to $5^\circ$, the expanding bandwidth
reduces the density of states and the effective coupling, and the peak
transition temperature along the strip drops from $103$~mK at $3.5^\circ$ to
$47$~mK at $5^\circ$.

The superconducting state in these strips shares a common pairing structure. At
$\Delta_D = 0$, both the $s$-wave-like and $f$-wave-like channels are invariant
under the threefold rotation $C_{3z}$ and are distinguished only by their even
and odd parity under inversion symmetry ($\bm k \to -\bm k$). A finite
displacement field breaks inversion symmetry while preserving $C_{3z}$ and the
emergent $\Gamma$--$\kappa$ mirror symmetry of the continuum model. The
zero-field distinction between $s$- and $f$-wave-like pairing is therefore no
longer protected by symmetry, and the two channels mix within the $A_1$
representation of $C_{3v}$. Across the entire finite-field superconducting
regime of twisted WSe$_2$, the leading gap belongs to this single symmetry
sector and forms an anisotropic sign-changing state, as represented by
Figs.~\ref{fig:tc-D-nu}(b)--\ref{fig:tc-D-nu}(d). Across most of the
$\Gamma$-centered Fermi contour, $\Delta(\bm k)$ stays positive but reverses
sign inside narrow angular windows around the three $\kappa$ corners, where the
van Hove saddle points reside. This sign reversal mitigates the Coulomb repulsion and creates six nodes along the Fermi surface. As $\theta$ increases from $3.5^\circ$ to $5^\circ$ and $\Delta_D$ from $22$ to $64$~meV, the positive gap weight shifts from the
broad segments between the $\kappa$ directions toward sharp peaks flanking the
negative dips at $\kappa$ [Fig.~\ref{fig:tc-D-nu}(d)].

A wider band also requires a larger interlayer potential difference to push the
saddle points toward $\kappa$ and reach the coupling strength needed for
pairing. The onset value of $\Delta_D$ therefore increases monotonically with
twist angle [Fig.~\ref{fig:tc-D-nu}(e)], consistent with the experimental trend
from $3.65^\circ$ to $5^\circ$~\cite{Xia2025,Guo2025}.
The agreement at the smallest angles is limited to this trend. At
$3.5^\circ$, the phonon-mediated strip sets in at $\Delta_D \approx 20$~meV and
extends from $\nu_h \approx 1.0$ to $1.35$, with $T_c$ peaking at $103$~mK
[Fig.~\ref{fig:tc-D-nu}(a)]. In twisted WSe$_2$ at $3.65^\circ$,
superconductivity instead appears near half filling at small displacement field,
next to a correlated insulator~\cite{Xia2025,Xia2026}. This normal state lies
outside our valley-degenerate metallic description, and the pairing there likely
involves the local moments and magnetic fluctuations of the nearby Mott
insulator in addition to moir\'e phonons.

\section{Discussion and conclusion}\label{sec:conclusion}

In this work, we develop a continuum theory of electron--phonon coupling
in twisted bilayer MoTe$_2$ and WSe$_2$ based on first-principles calculations
and study its role in superconductivity. We find that low-energy moir\'e
phonons dominate the coupling and that the in-plane deformation potential is
three to four times larger than the out-of-plane one. The coupling peaks along
the van Hove singularity and grows further under a displacement field through
layer polarization and the emergence of a higher-order saddle point. Because
the moir\'e bandwidth is only about an order of magnitude larger than these
phonon energies, we solve the full-bandwidth Eliashberg equations with both
phonon attraction and screened Coulomb repulsion. At zero displacement field,
the Coulomb repulsion suppresses conventional $s$-wave-like pairing along the
van Hove line and leaves an unconventional $f$-wave-like state at low hole
fillings. Applying a displacement field restores superconductivity in a narrow
strip along the van Hove trajectory, with a sign-changing $A_1$ gap carrying
six Fermi-surface nodes. The emergence of superconductivity
at finite field and the increase of its onset field with twist angle are
consistent with experiments on twisted WSe$_2$~\cite{Xia2025,Guo2025}. These results show that low-energy moir\'e
phonons strongly renormalize the narrow bands and help shape unconventional
pairing in twisted TMDs.

Our results apply to superconductivity that emerges from a
valley-degenerate metal near the van Hove singularity, where static RPA
screening describes the Coulomb repulsion, as in twisted WSe$_2$ near
$5^\circ$~\cite{Guo2025}. At smaller twist angles, the experimental
superconducting pocket near half filling borders a Mott
insulator~\cite{Xia2025,Xia2026}, and doping the Mott insulator also produces
stripe phases~\cite{ZhangY2026} and an extended strange metal with its own
superconducting dome~\cite{Xia2026b}. Our normal state contains none of these
correlated phases, so at these angles the comparison with experiment is limited
to the twist-angle trend of the onset field. Describing this regime requires
treating moir\'e phonons together with local moments, dynamical electronic
fluctuations, and multiband effects, and the momentum-resolved coupling
$g_{mn\nu}(\bm k,\bm q)$ obtained here provides the phonon input for such a
theory. Such a combined treatment is especially
needed in twisted MoTe$_2$, where superconductivity occurs both near the
valley-polarized fractional Chern insulators~\cite{XuF2025} and at larger twist
angles under a displacement field~\cite{Sun2026}. Because electron--phonon
coupling is particularly strong in MoTe$_2$, it is likely to play an important
role in both regimes, including chiral intravalley pairing in the
valley-polarized state.

Beyond superconductivity, our continuum approach
applies directly to phonon-limited transport, quasiparticle renormalization,
and lattice effects on correlated states. Since the parameterization relies only on untwisted bilayer inputs, moir\'e band structures, and a few $\Gamma$-point frozen-phonon calculations, it avoids the prohibitive cost of atomistic electron--phonon
calculations at general wave vectors. The same framework can be
extended to twisted heterobilayers, multilayers, and other van der Waals
moir\'e materials where lattice relaxation and low-energy moir\'e phonons
reshape the narrow bands.

\begin{acknowledgments}
We thank Chao-Xing Liu for helpful discussions. Generative AI tools were used to assist with code development and manuscript preparation. The authors take full responsibility for the accuracy and integrity of the content.
\end{acknowledgments}

\clearpage
\bibliography{references}

\end{document}